# Generative-AI Transformation of Banks and Financial Institutions: A Generalised Transformation Model and Its Validation on Open Data

Vasyl Lyashkevych
Ivan Franko National University of Lviv
Lviv, Ukraine
vasyl.liashkevych@lnu.edu.ua

Oleg Illiashenko
Leeds Beckett University
Leeds, United Kingdom
o.illiashenko@leedsbeckett.ac.uk

Larysa Zomchak
Ivan Franko National University of Lviv
Lviv, Ukraine
larysa.zomchak@lnu.edu.ua

Maksym Azarov
Ivan Franko National University of Lviv
Lviv, Ukraine
maksym.azarov@lnu.edu.ua

Mariia Lyashkevych
Ivan Franko National University of Lviv
Lviv, Ukraine
mariia.liashkevych@lnu.edu.ua

***Abstract*—Banks are evaluating GenAI and tool-using agents for customer operations, risk management, software engineering and data services. Existing guidance is largely supplied as reference architectures or strategic recommendations; fewer approaches specify decisions that can be evaluated with observations. We compare seven transformation strategies and the frameworks used to implement them, then formulate a Generalised Transformation Model (GTM) combining capability maturity, scenario requirements, regulatory risk and investment priorities. Readiness is assessed with open data from 135 countries. The four IMF preparedness pillars show high internal consistency (Cronbach $\alpha = 0.95$), and readiness is associated with digital financial use (Spearman $\rho = 0.87$; $\rho = 0.48$ after controlling for GDP). The weakest-capability gate improves out-of-sample fit under 80% of random weight configurations, although the mean improvement is modest; no corresponding relationship is found for bank cost-to-income ratios. We then evaluate ten GenAI scenarios using 732,123 CFPB bank-product complaints, three illustrative bank profiles and a two-year capability roadmap. Capability-based planning obtains 97–100% of the exact optimal value versus 93–96% for scoring, outranking and demand-based alternatives, but produces less stable rankings. Delivery capacity and readiness thresholds determine first-year feasible value, while value weights affect ranking; a one-level capability assessment error can reduce first-year value by as much as 68%. Ukraine has higher digital-service use than its readiness level predicts, with innovation and integration its lowest-scoring pillar. Further analysis covers financial propositions, evidence checks before decisions, risk-adjusted portfolios, cluster-derived archetypes and topic modelling of 1,145 research abstracts. The outputs include a deployment sequence for text analytics and evidence requirements for transformation audits.**

***Keywords*—generative AI, agentic AI, banking, digital transformation, capability-based planning, enterprise architecture, AI governance, readiness model, KPI, financial services**

## I. Introduction

### A. Motivation

Banks have applied machine learning to credit scoring, fraud detection and marketing for more than a decade [1]–[3]. LLMs have extended the range of feasible applications to unstructured documents, source code and conversational tasks [4]–[7]. Agent architectures additionally permit planning and the invocation of external tools [8]–[11]. Evidence from field studies includes a 14–15% productivity improvement in customer support and substantial improvements in writing and analytical work [12]–[14]. Estimates for banking place the potential value at 2.8–4.7% of industry revenue [15].

Deployment also changes banks' exposure to model failures and operational dependencies. Supervisory publications identify model risk, reliance on a small number of external providers, cyberattacks and fraud [16]–[18]. Under the EU AI Act, creditworthiness assessment is classified as high-risk [19]; DORA governs ICT risk and third-party arrangements [20], while existing model-risk requirements remain relevant [21], [22]. Ukraine has taken a preparatory regulatory approach through the Ministry of Digital Transformation [23]. In 2026, the National Bank of Ukraine initiated a discussion of responsible AI use by financial institutions [24].

An implementation programme must consequently address more than the selection of a model or a promising use case. Data management, infrastructure, agent permissions, workforce capability and regulatory controls affect one another. Although existing consulting methods and vendor architectures describe many of these components, they do not by themselves specify how institutional capability affects feasible scenarios and their expected value. We formulate and examine that relationship using a model with explicit variables and empirical checks.

### B. Research Questions

Seven questions delimit the review and the model evaluation:

- RQ1: Which research, technology and regulatory trends shape GenAI transformation in banking?
- RQ2: Which transformation approaches exist, and which problems do they solve or leave open?
- RQ3: Which methodologies, architecture frameworks, planning methods and metrics support the transformation?
- RQ4: Can the transformation be described by a formal model whose readiness part is valid on open data?
- RQ5: Which ten GenAI scenarios matter most, and how does capability-based planning rank them for different banks?
- RQ6: What should an auditor or adviser check before assessing the transformation of a financial institution?
- RQ7: What does text analytics contribute, and how should it be embedded in scenarios, roadmaps and frameworks?

Sections III–V address RQ1–RQ3; Sections VI–VII develop and assess the model for RQ4. Scenario selection in Sections VIII–IX addresses RQ5, Section XI provides the audit material for RQ6, and the text-analytics analysis in Section X addresses RQ7.

### *C. Contributions*

The contribution is a connected treatment of transformation strategy and deployment decisions. Seven established approaches are compared against their organisational and technical requirements. The Generalised Transformation Model (GTM) then relates capability maturity to readiness, scenario feasibility, risk-adjusted priority, investment leverage and staged deployment. Its readiness measure is tested with observations from 135 countries. A separate scenario analysis uses evidence from 19 million consumer complaints, three bank archetypes and a two-year investment horizon; capability-based planning is evaluated against five prioritisation methods and an exact optimum. The resulting decision rules are expressed as financial propositions, evidence checks, a text-analytics sequence and an audit checklist. The work draws on earlier results concerning financial proposals [25]–[27], GenAI architectures [28]–[30], risks of LLM-based software [31] and composite functional-state assessment [32].

## II. Review Method

### *A. Design*

We use a design-science research structure [33]. The literature provides concepts and constraints; the GTM specifies the proposed decision artefact; and the country-level and scenario experiments examine its behaviour. Source selection and synthesis follow structured-review guidance from software engineering and information systems [34], [35]. The contribution of each source class is identified in Table I.

TABLE I. Source Classes of the Review

| Source class | Examples | Use in this paper |
| --- | --- | --- |
| Regulation and supervision | EU AI Act, DORA, EBA, BCBS, FSB, BIS, NBU | Constraints, risk tiers, governance requirements |
| Standards and frameworks | ISO/IEC 42001, NIST AI RMF, TOGAF, BIAN, DAMA | Methodologies, architecture, controls |
| Academic research | LLMs, agents, MLOps, credit ML, productivity | Technology state, evidence of value and risk |
| Industry evidence | Evident AI Index, McKinsey value pools | Benchmarks and value priors |
| Open data | IMF AIPI, Global Findex, WDI, CFPB, OpenAlex | Validation, demand evidence, trends |
| Own prior work | 15 publications of the author | Financial proposals, frameworks, risk, metrics |

Regulatory documents were used to define constraints, research and industry evidence to identify mechanisms and plausible benefits, and public datasets to test statements that admit quantitative assessment.

### *B. Search and Bibliometric Trend*

For the bibliometric analysis, OpenAlex [36] records were counted by publication year if the title or abstract matched one of five topic queries: machine learning in banking, LLMs in banking, generative AI in banking, agentic AI in finance, or AI governance in finance. These counts describe the indexed literature rather than adoption by financial institutions. The time series are plotted in Fig. 1.

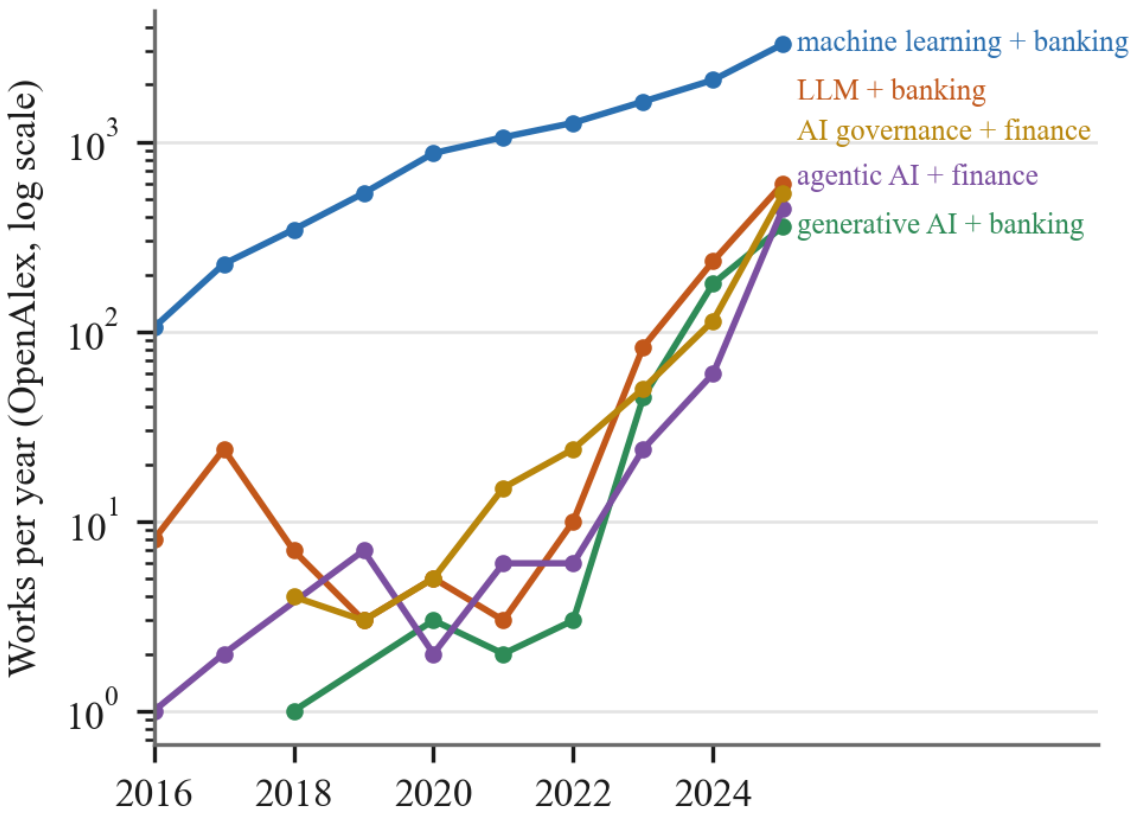

Fig. 1. Works per year in OpenAlex for five queries on AI in banking and finance (2016–2025, log scale).

OpenAlex counts for machine learning in banking increased from 105 in 2016 to 3,279 in 2025. GenAI-related publications were scarce before 2023 and rose approximately tenfold over the next two years. Between 2023 and 2025, LLMs in banking increased from 83 to 603 publications, generative AI from 45 to 359, agentic AI from 24 to 447, and AI governance from 50 to 535. The sharpest increases in 2025 concern agents and governance, consistent with stronger research attention to tool-using systems and their oversight.

## III. Trends and Technologies

### *A. Market and Adoption Trends*

Five developments are particularly relevant to bank transformation. AI capability remains unevenly distributed: the Evident AI Index assesses 50 major banks on talent, innovation, leadership and transparency, with persistent leaders [37]. Reported productivity benefits are concentrated in customer operations, software engineering and other knowledge-intensive work [12], [13], [38], whereas macroeconomic estimates remain more restrained [39]. Digital financial use continues to expand: across 89 economies with comparable Global Findex observations, the median share of adults making or receiving a digital payment grew by 4.1 percentage points between 2021 and 2024 [40]. Competition from BigTech and FinTech firms continues to affect incumbents [41]–[44]. At the same time, supervisory expectations increasingly specify operational and model controls rather than only broad principles [45]–[47].

### *B. Technology Stack*

The technologies needed to support these workloads, together with their principal risks, are grouped by architectural layer in Table II.

Foundation models and instruction tuning supply the language-processing component [48], [49]. RAG connects generated answers to governed bank documents [50], whereas reasoning and tool-use patterns support multi-step agents [8], [51], [52]. LangGraph and Semantic Kernel provide orchestration facilities [53], [54], while cloud services from AWS and Google supply managed deployment options [55]–[57]. MCP and A2A address interoperability between agents and tools [58], [59]. BloombergGPT and FinGPT demonstrate the role of domain-oriented financial data [60]–[63], although a general model connected to an appropriate retrieval system may be more practical for many institutional tasks.

TABLE II. TECHNOLOGY LANDSCAPE FOR GENAI IN BANKING

| Layer | Technologies | Main risks |
| --- | --- | --- |
| Foundation models | Proprietary and open LLMs, fine-tuning (LoRA), instruction tuning | Hallucination, bias, vendor lock-in |
| Knowledge access | RAG, vector search, document intelligence | Stale or leaked content, weak citations |
| Agents and orchestration | ReAct, multi-agent frameworks, LangGraph, AutoGen, Semantic Kernel | Uncontrolled tool use, error cascades |
| Interoperability | Model Context Protocol (MCP), Agent2Agent (A2A) | Over-broad permissions, prompt injection |
| Cloud AI services | Amazon Bedrock and AgentCore, SageMaker; Google Vertex AI, Agent Development Kit | Concentration, data residency |
| ML/LLMOps | Model registry, evaluation, monitoring, CI/CD, FinOps | Silent drift, unmanaged cost |
| Data platform | CDWH, lakehouse, data mesh, catalogue, lineage | Poor quality, unclear ownership |
| Security and assurance | Guardrails, red-teaming, OWASP LLM Top 10, MITRE ATLAS | Jailbreaks, data exfiltration |

Our earlier comparison of enterprise frameworks found evaluation procedures and operational practices more consequential than the framework name itself [28].

### *C. Risk and Regulation*

LLM-based systems can produce unsupported content [64], reproduce social biases [65], [66] and respond to instructions embedded in untrusted material [67]. AI-enabled cyberattacks complicate safety assessment in autonomous settings [68], and LLM-assisted software development introduces supply-chain and implementation risks [31]. The corresponding controls span AI management and risk standards [69]–[72], the NIST AI RMF and its GenAI profile [73], [74], threat taxonomies [75], [76], explainability methods [77], [78], and model and dataset documentation [79], [80]. They operate alongside data-protection obligations [81], lending rules [82], ICT-security guidance [83], trustworthy-AI principles [84] and operational-resilience requirements [85]. Fair lending warrants specific attention, as learned credit models can produce unequal outcomes across population groups [3], [86].

## IV. COMPARATIVE ANALYSIS OF TRANSFORMATION APPROACHES

The seven approaches compared in Table III represent different starting points for GenAI deployment. Institutions may combine them rather than follow a single prescribed path. Use-case pilots provide early evidence of benefit but seldom establish reusable infrastructure or consistent governance. A platform-first programme can improve reuse while delaying initial delivery.

Data-first programmes address governance and quality weaknesses associated with BCBS 239 [87]; core-modernisation programmes tackle legacy integration, sometimes using GenAI-assisted migration itself [88], [89]. Agent-led redesign extends automation across processes but demands mature operational controls.

TABLE III. COMPARISON OF GENAI TRANSFORMATION APPROACHES IN BANKING

| Approach | Problems solved | Advantages | Disadvantages |
| --- | --- | --- | --- |
| 1. Use-case-led pilots | Quick proof of value | Fast, cheap, visible | Pilot sprawl, no reuse, weak governance |
| 2. Platform-first (AI CoE) | Reuse, shared controls | Economies of scale, one guardrail stack | Slow first value, central bottleneck |
| 3. Data-first | Data quality, lineage, BCBS 239 | Durable base for all AI | Long payback, hard to fund |
| 4. Agentic process redesign | End-to-end process cost | Largest value per process | High risk, needs mature controls |
| 5. Vendor-embedded AI | Speed for standard functions | Low build effort | Lock-in, limited differentiation |
| 6. Core-modernisation-led | Legacy debt, integration | Unblocks APIs and data | Expensive, long, risky migration |
| 7. Risk-and-compliance-first | Regulatory exposure | Licence to scale, trust | Can stall innovation if alone |

The distinction matters because each path changes a different subset of capabilities, and deficient capabilities can prevent deployment regardless of projected use-case value. A workable sequence often begins with narrowly scoped pilots, continues with shared data and platform services, and reaches agent-mediated process redesign only after evaluation and access controls are established. The sequence is contingent on the bank's measured capability gaps rather than on a fixed technology timetable.

## V. METHODOLOGIES, FRAMEWORKS AND METRICS

### *A. Methodologies and Frameworks*

Table IV identifies how the reviewed methods and standards contribute to architecture, capability assessment, delivery or assurance.

TABLE IV. METHODOLOGIES AND FRAMEWORKS AND THEIR ROLE

| Framework | Purpose | Role in GenAI transformation |
| --- | --- | --- |
| TOGAF ADM, ArchiMate | Enterprise architecture method and language | Baseline and target architecture, roadmap |
| Zachman | Architecture classification | Completeness check of views |
| BIAN | Banking service landscape | Map scenarios to service domains |
| Capability-based planning | Plan by capabilities, not projects | Gap analysis, investment order |
| BPMN, DMN | Process and decision models | Agent process redesign, decision logic |
| DAMA-DMBOK, DCAM | Data management bodies of knowledge | Data governance maturity |
| CRISP-DM, CRISP-ML(Q) | Analytics and ML process models | Use-case delivery with quality gates |
| MLOps maturity | Automation of ML life cycle | LLMOps platform target state |
| NIST AI RMF, ISO/IEC 42001 | AI risk and management systems | Governance, controls, audit |
| Balanced scorecard, OKR | Strategy measurement | KPI system and value tracking |
| AHP, TOPSIS, ELECTRE | Multi-criteria decision methods | Scenario prioritisation |

TOGAF and related enterprise architecture methods structure baseline, target state and transition work [90]–[92], while BIAN supplies banking-service terminology [93]. Capability-based planning [94] relates investment to the maturity needed for a scenario, instead of treating projects as independent units. BPMN and DMN specify processes and decisions subject to agent-based redesign [95], [96]. DAMA-DMBOK and DCAM support assessments of data management [97], [98]; data-mesh and lakehouse designs inform data-platform options [99], [100]. CRISP-DM, CRISP-ML(Q) and MLOps research describe delivery and operational assurance [101]–[105]. AHP, TOPSIS and outranking methods offer alternative prioritisation rules [106]–[108]; non-compensatory methods are particularly pertinent where a missing mandatory control cannot be offset by expected value. The architecture metamodel [29] and data-architecture reconstruction method [30] inform the structural and lineage elements used in Section VI.

### *B. Reference Target Architecture*

The reference architecture in Fig. 2 combines the reviewed architecture and cloud-service patterns. Six functional layers are connected to a cross-cutting governance and security layer.

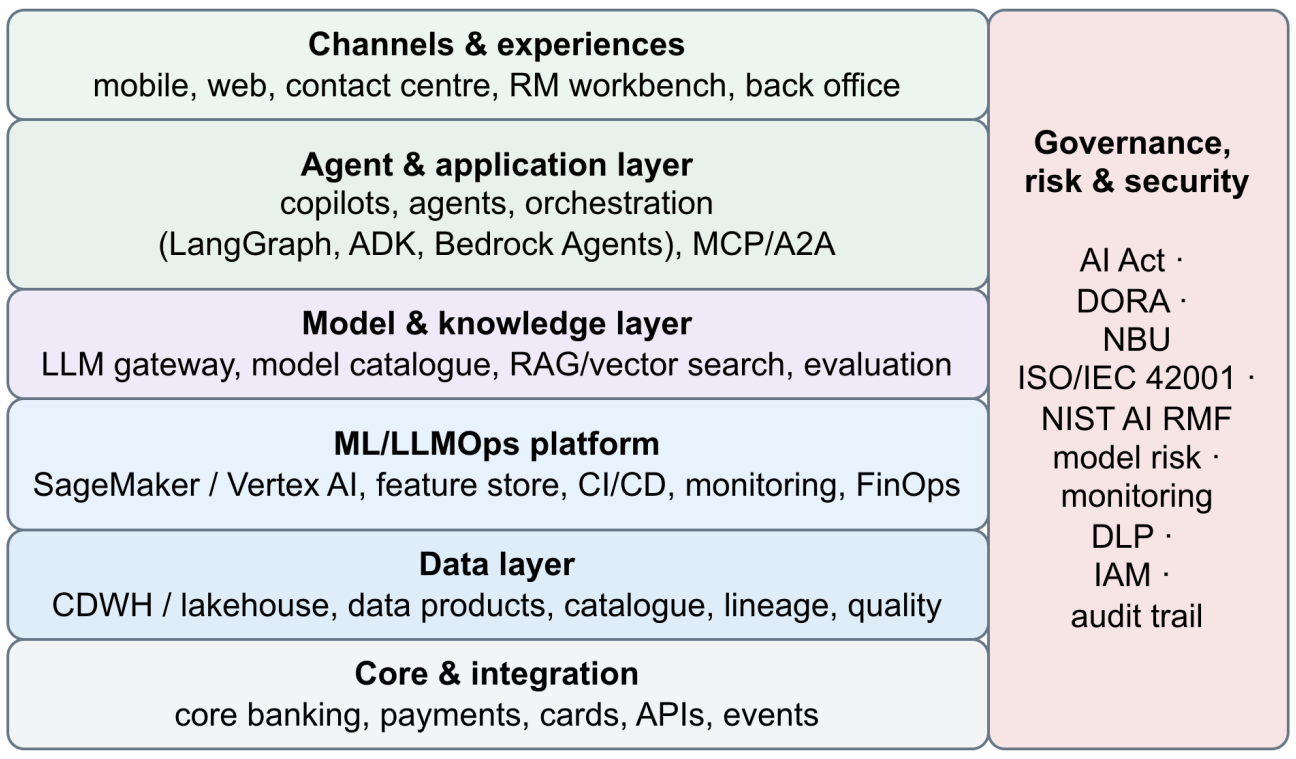

Fig. 2. Reference target architecture for GenAI and agents in a bank.

The separation reflects different rates of change. Customer channels and agent applications are typically revised more often than data platforms and core-banking integrations. Governance cannot be assigned to a single technical tier: AI Act and DORA obligations, model validation, data access and supplier controls apply across the stack. Section VIII uses these layers to organise the twelve institutional capabilities.

### *C. KPIs, Metrics and Modelling Tools*

Table V specifies measures of economic value, user adoption, risk, response quality, resilience and data reliability. Its structure follows the balanced-scorecard approach [109].

Interpretation of the KPI system requires baselines and repeatable measurement. Cost and adoption outcomes should be compared with pre-deployment observations. Quality scores require independent expert sampling because automated LLM judges may disagree or drift [110], [111]; failure-aware trace triage can concentrate review effort on suspect outputs [112]. For critical controls, composite scores should not allow excellence in one dimension to conceal failure in another, as in the functional-state approach [32], and changes should be monitored over time [113].

TABLE V. KPI System for GenAI Transformation

| Dimension | KPI | Definition |
| --- | --- | --- |
| Value | Cost-to-serve per case | Operating cost per resolved request, before and after |
| Value | Revenue uplift | Incremental revenue from personalised offers, A/B tested |
| Adoption | Active use rate | Share of target users using the tool weekly |
| Adoption | Automation rate | Share of cases closed without human hand-off |
| Quality | Answer accuracy | Share of sampled outputs judged correct by experts |
| Quality | Groundedness | Share of answers supported by retrieved sources |
| Risk | Incidents per 10k interactions | Harmful, wrong or non-compliant outputs |
| Risk | Model risk findings | Open validation findings by severity |
| Resilience | Fallback success | Share of failures handled by a safe fallback |
| Data | Lineage coverage | Share of critical data elements with lineage |
| Cost | Cost per 1k interactions | Model, infrastructure and review cost |
| Evidence | Evidence coverage C_e | Share of decision-critical inputs backed by verified evidence |
| Evidence | REVIEW rate | Share of decisions deferred for insufficient evidence |
| Evidence | Point-in-time violations | Inputs used before they were available, per 1k decisions |
| Quality | Selective risk | Error rate on the decisions the system did not defer |
| Text | Extraction F1 | Field-level precision and recall against a gold set |
| Text | Faithfulness | Share of answer statements supported by retrieved text |

Contextual dashboards can support operational and executive review [114], [115]. ArchiMate is suited to architecture and capability views, BPMN and DMN to workflows and decisions, and heatmaps to maturity gaps. Evidence coverage and REVIEW rates follow evidence-aware decision support [25] and selective classification [116], while AI-quality models provide a basis for organising output measures [117], [118].

## VI. Generalised Transformation Model

### *A. Concepts*

The GTM represents a bank by a vector of capability maturity levels and by its position in a staged transformation process. External demand and regulatory conditions affect feasible choices, while investment changes subsequent maturity. The formulation is informed by resource-based and dynamic-capabilities theory [119], [120], digital-transformation studies [121], [122] and technology-adoption research [123]–[125]. Figure 3 depicts the dependencies; notation is given in Table VI.

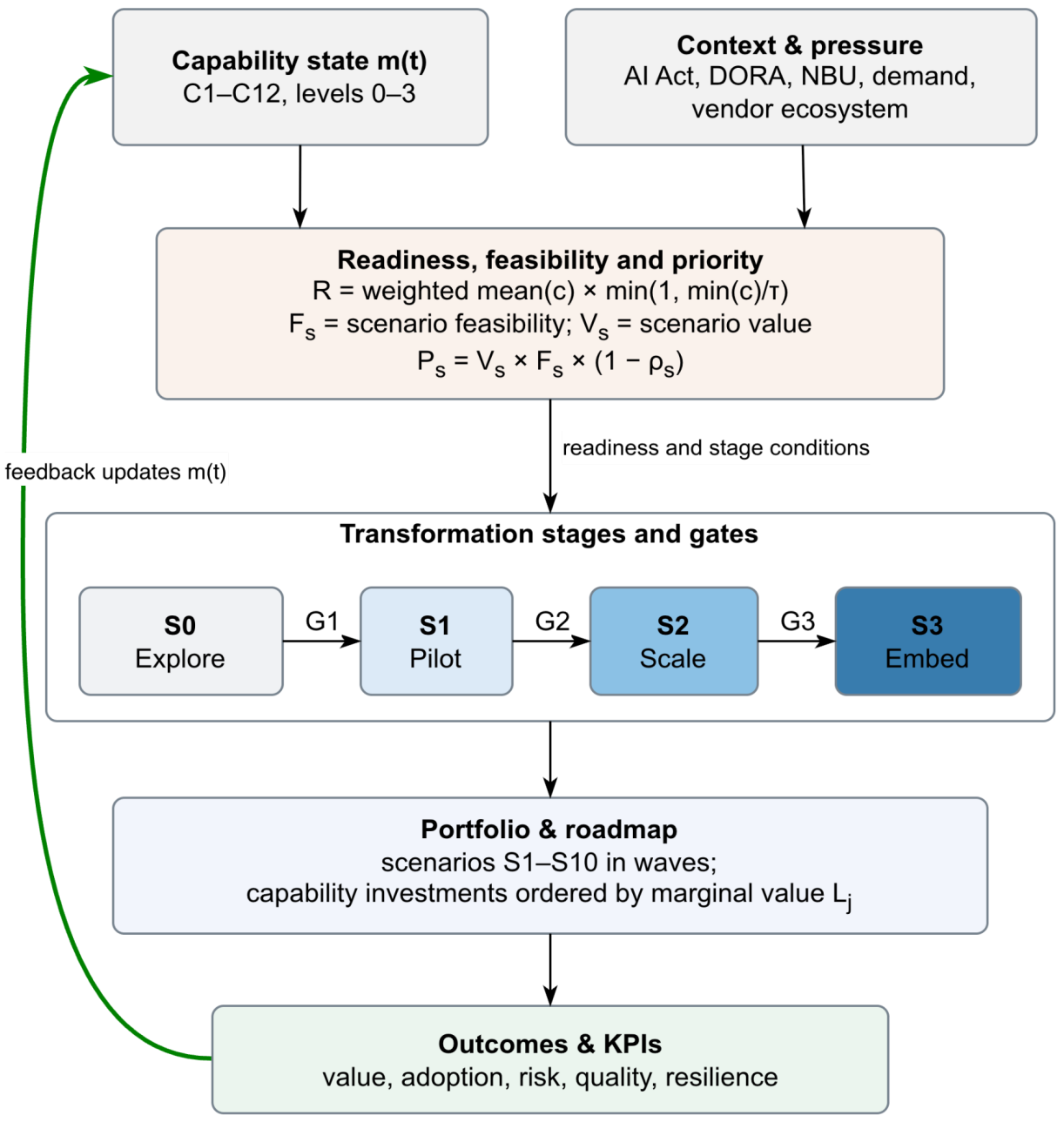

Fig. 3. Structure of the Generalised Transformation Model (GTM).

Current capability levels and external conditions enter the readiness assessment. Scenario requirements then constrain feasibility, while value and risk affect priority. Investments selected for the portfolio change the maturity vector; observed deployment outcomes provide evidence for the next assessment cycle.

TABLE VI. Notation of the GTM

| Symbol | Meaning |
| --- | --- |
| J | Set of capabilities $j$ (C1–C12 for a bank; four pillars at country level) |
| $m_{j(t)}, c_j$ | Maturity of capability $j$ (0–3), or its normalised level in [0, 1] |
| $w_j$ | Weight of capability $j$, $w_j \ge 0$, $\Sigma w_j = 1$ |
| $\tau$ | Gate threshold for the weakest capability |
| $R$ | Readiness index |
| $S, r_{sj}$ | Scenarios and the level of capability $j$ they require |
| $v_s, d_s, \rho_s$ | Value prior, demand index and regulatory risk discount of scenario $s$ |
| $F_s, P_s$ | Feasibility and priority of scenario $s$ |
| $L_j$ | Marginal value of raising capability $j$ by one level |
| $G_k$ | Stage gates between S0 Explore, S1 Pilot, S2 Scale and S3 Embed |

For bank assessments, maturity ranges from 0 (absent) to 3 (optimised), with intermediate levels 1 (initial) and 2 (managed). The country-level analysis uses continuously valued indicators instead.

## *B. Formalisation*

Readiness. Let $c_j \in [0, 1]$ denote normalised maturity levels. A weighted mean gives $R_c = \sum_j w_j c_j$. To prevent a high score in one area from compensating completely for a missing prerequisite, the GTM defines $R = R_c \cdot min\left(1, \frac{min_j c_j}{\tau}\right)$. When the lowest capability falls below $\tau$, the aggregate is reduced proportionally; otherwise readiness equals the weighted mean. The choice follows non-compensatory aggregation principles [108], [126]. Neither an advanced model platform nor strong business demand compensates for absent mandatory controls or unavailable data.

Feasibility and priority. For scenario s, the required maturity for capability j is $r_{sj}$. Sufficiency for capability $j$ is calculated as $f_{sj} = min\left(1, \frac{m_j}{r_{sj}}\right)$. Scenario feasibility combines the mean sufficiency with a weakest-requirement gate: $F_s = mean_j f_{sj} \cdot min\left(1, \frac{min_j f_{sj}}{\tau}\right)$. The scenario value is $V_s = v_s(1 + 0.5d_s)$, using prior $v_s$ and measured demand $d_s \in [0, 1]$. Risk-adjusted priority is $P_s = V_s F_s(1 - \rho_s)$. The regulatory discount $\rho_s$ is set to 0 for minimal-risk, 0.1 for limited-risk and 0.3 for high-risk systems under the AI Act [19].

Leverage and roadmap. A unit increase in capability j changes the aggregate risk-adjusted value by $L_j = \sum_s V_s(1 - \rho_s)\left[F_s(m + e_j) - F_s(m)\right]$, where $e_j$ denotes a one-level increment. At each planning step, the greedy roadmap selects the available improvement with the greatest $L_j$. This permits investment in a capability used by several scenarios rather than in the most visible scenario alone.

Stages. GTM stage S0 (Explore) corresponds to $R < 0.45$, S1 (Pilot) to $0.45 \le R < 0.60$, S2 (Scale) to $0.60 \le R < 0.75$, and S3 (Embed) to $R \ge 0.75$. Numerical readiness is not sufficient for progression. G1 requires a named governance owner and an evaluation procedure; G2 also requires a shared platform and baseline KPIs; G3 requires controlled agent actions and audit trails. Because the aggregation and sufficiency rules are monotonic, improving one capability cannot reduce R, $F_s$ or $P_s$. Weak capabilities nevertheless restrict readiness.

## *C. Calibration Variables and Decision Functions*

Calibration inputs are kept explicit rather than hidden in expert judgements. The scalar parameter vector is $\theta = \left(\tau, \lambda, \rho_{lim}, \rho_{high}, F^*, \beta, \kappa_{int}\right)$; scenario values, requirements and assessed maturity remain in v, r and m. The value term is $V_s = \kappa_s v_s(1 + \lambda d_s)$, with $\kappa_s = 1$ for customer-facing cases and $\kappa_{int}$ for internal use cases. Regulatory discounts satisfy $\rho_s \in \{0, \rho_{lim}, \rho_{high}\}$. A scenario meets the deployment requirement if $F_s \ge F^*$, and $\beta$ specifies the number of capability levels that can be raised each half-year. The decision mapping is $D = \Phi(m, r, v, d; \theta)$. It returns D1 (the three highest-ranked scenarios), D2 (the first capability investment, $argmax_j L_j$) and D3 (scenarios available after one year, following $2\beta$ leverage-based increments, and their adjusted total value). Table VII gives the defaults, calibration ranges and evidence sources.

TABLE VII. CALIBRATION VARIABLES OF THE GTM

| Var. | Meaning | Default (range) | Calibrated from |
| --- | --- | --- | --- |
| τ | Gate threshold of the weakest capability | 0.60 (0.30–0.90) | Cross-validation on outcome data; risk appetite |
| λ | Weight of observed demand in value | 0.50 (0–1.5) | Customer-pain cost analysis; strategy |
| ρ_lim | Discount for limited-risk scenarios | 0.10 (0–0.30) | AI Act transparency duties; risk appetite |
| ρ_high | Discount for high-risk scenarios | 0.30 (0–0.80) | AI Act Annex III; model-risk policy |
| F* | Feasibility needed for go-live | 0.75 (0.50–0.95) | Go-live policy; minimum control coverage |
| β | Capability levels raised per half-year | 3 (1–5) | Historical delivery throughput |
| κ_int | Value of internal vs customer scenarios | 1.0 (0.5–1.5) | Business cases; cost-to-income targets |
| v_s | Value prior of scenario s | 1–5 | Business cases; benchmarks |
| r_sj | Required level of capability j | 0–3 | Architecture and risk review |
| m_j | Current maturity of capability j | 0–3 | Evidence-based assessment, two assessors |

Calibration inputs have different owners and evidence sources. Risk appetite determines the policy settings (ρ_lim, ρ_high and F*), which require risk-committee approval. The parameters τ, λ, β and v_s can be informed by outcome validation, complaint costs, historical delivery and business cases, respectively. Current and required maturity levels (m_j and r_sj) are assessed from documented capability evidence and an architecture review. The calibration procedure comprises six actions:

- Document the maturity assessment for every m_j against Table XXIV. Use two independent assessors and retain unresolved differences.
- Assign each r_sj after reviewing the scenario architecture, dependencies and risk controls.
- Obtain risk-committee approval for ρ_lim, ρ_high and F* under the institution's risk-appetite policy.
- Derive β from completed programmes and their measured rate of capability improvement.
- Estimate v_s, κ_int and λ from scenario business cases and the observed cost of customer complaints.
- Calibrate τ using internal outcomes where possible; otherwise retain the country-level estimate 0.60 as a provisional value.

The sensitivity results in Section VIII-G indicate which parameters require the most careful calibration before priorities are approved.

### *D. Evidence-Aware Decision Gate*

The sensitivity tests in Section VIII-G indicate that an erroneous maturity assessment can change a proposed plan more than variation in a policy parameter. We therefore add an evidence check before releasing recommendations, drawing on evidence-aware financial decision support [25], [26], [127] and assessment of critical systems [128]. The decision-critical set J* contains capabilities whose one-level change alters D1, D2 or D3. A maturity level counts as verified when documents support it and a second assessor confirms it. Coverage is $C_e = \frac{|verified \cap J^*|}{|J^*|}$. A REVIEW outcome is returned if $C_e < \tau_e$, if assessors disagree on a critical level, or if a mandatory control is absent. The bank sets τ_e according to the decision error it can tolerate; Section VIII-H studies this choice. Coverage measures verified inputs, not the probability that a recommendation is correct.

### *E. Risk-Aware Portfolio Objective*

The risk-adjusted priorities depend on uncertain estimates of maturity, requirements and value. Adapting mean–variance portfolio selection [129] and the evidence penalty used for financial offers [25], we select k scenarios through

$$\Pi^* = argmax_{\Pi} \left\{ E\left[\sum_{s \in \Pi} P_s\right] - \lambda_r \cdot SD\left[\sum_{s \in \Pi} P_s\right] - \eta \cdot U(\Pi) \right\}$$

. Expected priority and its standard deviation are estimated from Monte Carlo draws; $\lambda_r \geq 0$ controls aversion to variability, while U(Π) counts unverified critical capabilities used by the portfolio. If $\lambda_r = \eta = 0$, the objective reduces to maximising expected priority. Since P_s depends nonlinearly on the gated maturity vector, the expected priority need not equal its value at the mean inputs.

### *F. Hypotheses for Validation*

Bank-level capability observations are generally not disclosed, so public cross-country data offer a limited test of the readiness formulation. The IMF AI Preparedness Index (AIPI) [130] comprises digital infrastructure, human capital, innovation and economic integration, and regulation and ethics. These correspond approximately to the GTM groups for data and platform, talent, innovation and ecosystem, and governance. Digital financial use is measured using Global Findex indicators [40]. Five hypotheses guide validation: V1 concerns the common construct measured by the four pillars; V2 tests prediction beyond income; V3 examines stage ordering; V4 examines bank efficiency; and V5 tests sensitivity to weights and omitted pillars.

## VII. VALIDATION ON OPEN DATA

### *A. Data*

The validation sample joins the four 2023 AIPI pillars [130] to four Global Findex outcomes—digital payments, online bill payment, online purchases and account ownership—from 2021 or later [40]. GDP per capita at purchasing-power parity and internet use come from WDI [131]; the cost-to-income ratio comes from the Global Financial Development Database [132]. Scaling each AIPI pillar by its maximum weight of 0.25 gives $c_j \in [0, 1]$. Outcome A is the first principal component of the four Findex measures, explaining 91.6% of their variance with similar loadings. Complete observations are available for 135 countries. We used scikit-learn and SciPy [133].

### *B. Construct and Criterion Validity*

The four AIPI pillars exhibit strong consistency (Cronbach’s $\alpha = 0.948$ [134]); their first principal component accounts for 89.2% of variance, and no pairwise correlation is below 0.77. This supports their use as indicators of a shared readiness dimension while retaining differences in country profiles.

For the criterion test V2, we selected $\tau$ by ten-fold cross-validation across the interval 0.30–0.90. The best fit occurs at $\tau = 0.60$. Results for the four aggregation rules are compared in Table VIII.

TABLE VIII. Criterion Validity of Readiness Aggregators (135 Countries)

| Aggregator | $\rho$ | $\rho$ \| GDP | CV $R^2$ | CV $R^2$ + GDP |
| --- | --- | --- | --- | --- |
| Weighted mean | 0.873 | 0.499 | 0.747 | 0.744 |
| Geometric mean | 0.876 | 0.509 | 0.747 | 0.744 |
| Weakest pillar | 0.861 | 0.442 | 0.717 | 0.715 |
| GTM (gated mean) | 0.870 | 0.480 | 0.755 | 0.751 |

Each aggregator has a strong correlation with digital financial use ($\rho = 0.86–0.88$, $p < 10^{-40}$) and a weaker correlation after conditioning on log GDP per capita ($\rho = 0.44–0.51$, $p < 10^{-7}$). GDP alone gives cross-validated $R^2 = 0.606$; adding GTM readiness increases it to 0.751. GTM has the highest cross-validated $R^2$ of the four rules, although the difference from the weighted mean is small. Bootstrap analysis gives an in-sample improvement of 0.007 [-0.012, 0.025] [135]. V2 supports the general readiness construct but does not establish a decisive gain from the gate.

## C. Stage Validity

The distribution of digital-service use across the four GTM stages is reported in Table IX and Fig. 4 (V3).

TABLE IX. Digital Use of Financial Services by GTM Stage

| Stage | Countries | Mean R | Mean A | Digital pay % | Online bills % |
| --- | --- | --- | --- | --- | --- |
| S0 Explore | 90 | 0.23 | -1.06 | 50.5 | 20.0 |
| S1 Pilot | 13 | 0.52 | 1.26 | 80.9 | 46.8 |
| S2 Scale | 23 | 0.68 | 2.35 | 94.7 | 60.8 |
| S3 Embed | 9 | 0.77 | 2.82 | 97.7 | 71.9 |

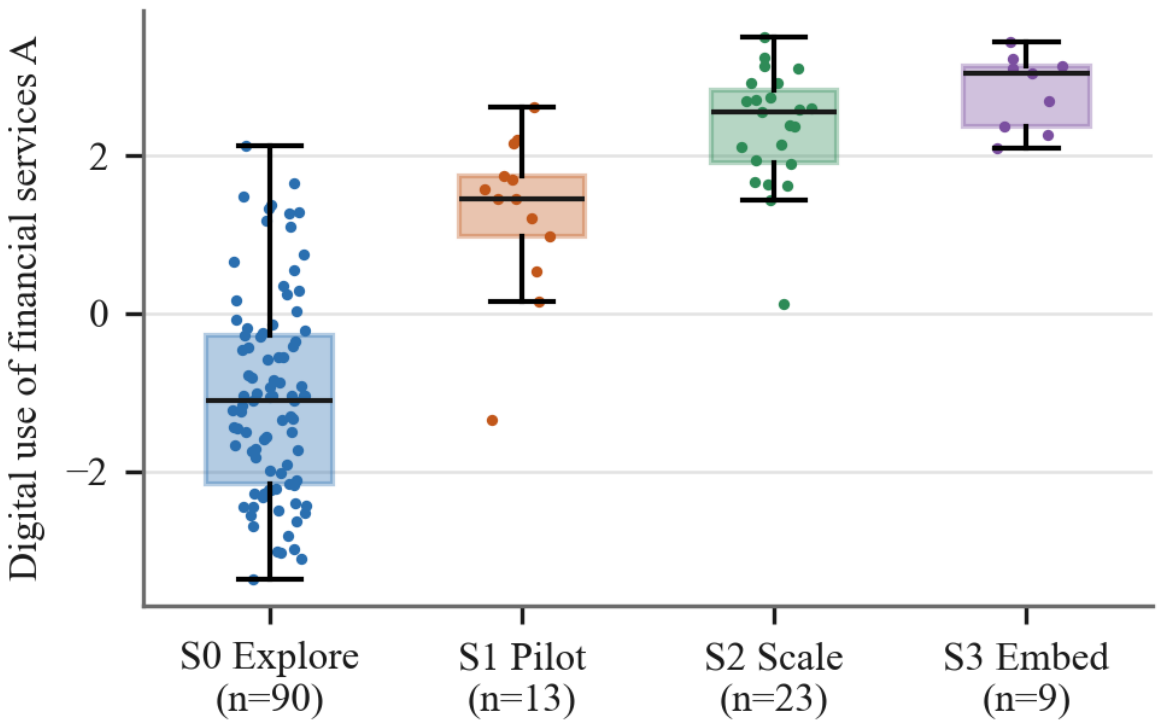

Fig. 4. Digital use of financial services A by GTM stage (135 countries).

Digital financial use increases across the stages: the share making or receiving digital payments rises from 50% in S0 to 98% in S3, while online bill payment rises from 20% to 72%. The Kruskal–Wallis test [136] yields $H = 81.6$ ($p < 10^{-16}$), and Spearman correlation between stage rank and A is 0.78. These results support V3. The weakest-pillar gate places 90 of 135 countries in S0 even when their other pillars are stronger.

## D. Bank Efficiency and Robustness

V4 is not supported. The association between readiness and the bank cost-to-income ratio is $\rho = -0.017$ ($p = 0.85$); after controlling for GDP it is $\rho = -0.060$ ($p = 0.49$; $n = 130$). National preparedness is thus insufficient to predict bank operating efficiency. The bank-level analysis must consider how preparedness is converted into actual service deployments. Robustness tests provide qualified support for V5. Across 1,000 weight vectors sampled from a uniform Dirichlet distribution, median cross-validated $R^2$ was 0.745 for the GTM and 0.728 for the weighted mean; the GTM performed better in 80% of draws. Removing a single pillar produced $R^2$ values from 0.713 without digital infrastructure to 0.768 without innovation and integration. The infrastructure dimension contributes the most predictive information in this sample.

## E. Ukraine and Peers

Ukraine's position relative to selected countries is shown in Table X and Fig. 5. Its pillar scores are 0.58 for digital infrastructure, 0.58 for talent, 0.40 for innovation and integration, and 0.49 for governance. Although their weighted mean is 0.51, the weakest-pillar adjustment gives readiness of 0.34. On this measure, Ukraine falls into stage S0.

TABLE X. Capability Levels and Readiness of Ukraine and Peers

| Country | DI | HC | IEI | RE | R | Stage | Pay % |
| --- | --- | --- | --- | --- | --- | --- | --- |
| Ukraine | 0.57 | 0.58 | 0.40 | 0.49 | 0.34 | S0 | 83 |
| Poland | 0.66 | 0.57 | 0.57 | 0.58 | 0.56 | S1 | 82 |
| Romania | 0.61 | 0.53 | 0.59 | 0.60 | 0.52 | S1 | 64 |
| Hungary | 0.64 | 0.51 | 0.56 | 0.55 | 0.47 | S1 | 86 |
| Czechia | 0.68 | 0.62 | 0.64 | 0.65 | 0.65 | S2 | 94 |
| Slovak Republic | 0.66 | 0.58 | 0.55 | 0.57 | 0.54 | S1 | 95 |
| Lithuania | 0.71 | 0.67 | 0.59 | 0.69 | 0.65 | S2 | 91 |
| Estonia | 0.81 | 0.74 | 0.64 | 0.87 | 0.76 | S3 | 99 |
| Moldova | 0.52 | 0.51 | 0.39 | 0.50 | 0.31 | S0 | 50 |
| Georgia | 0.48 | 0.53 | 0.53 | 0.58 | 0.43 | S0 | 69 |
| Germany | 0.74 | 0.74 | 0.72 | 0.82 | 0.75 | S3 | 99 |
| United Kingdom | 0.73 | 0.69 | 0.65 | 0.85 | 0.73 | S2 | 99 |
| United States | 0.75 | 0.73 | 0.73 | 0.87 | 0.77 | S3 | 93 |

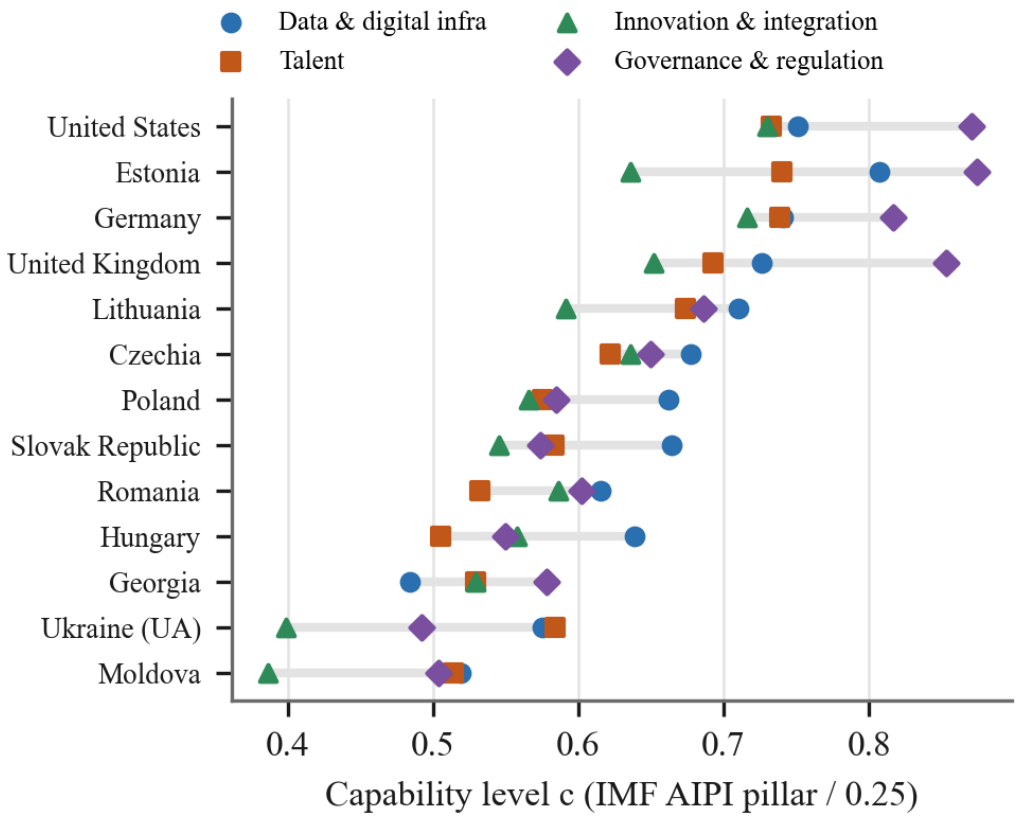

Fig. 5. Capability profiles of Ukraine and peers (IMF AIPI pillars divided by 0.25).

The adoption indicator tells a different story. Ukraine's digital financial use exceeds that of 74% of countries; its residual from a model that includes readiness and income is greater than the residuals of 98% of the sample (Fig. 6). Innovation and integration, rather than observed customer demand, appear to constrain its readiness profile. Poland, Romania and Hungary have more even profiles and reach S1, whereas Moldova exhibits a pattern closer to Ukraine's.

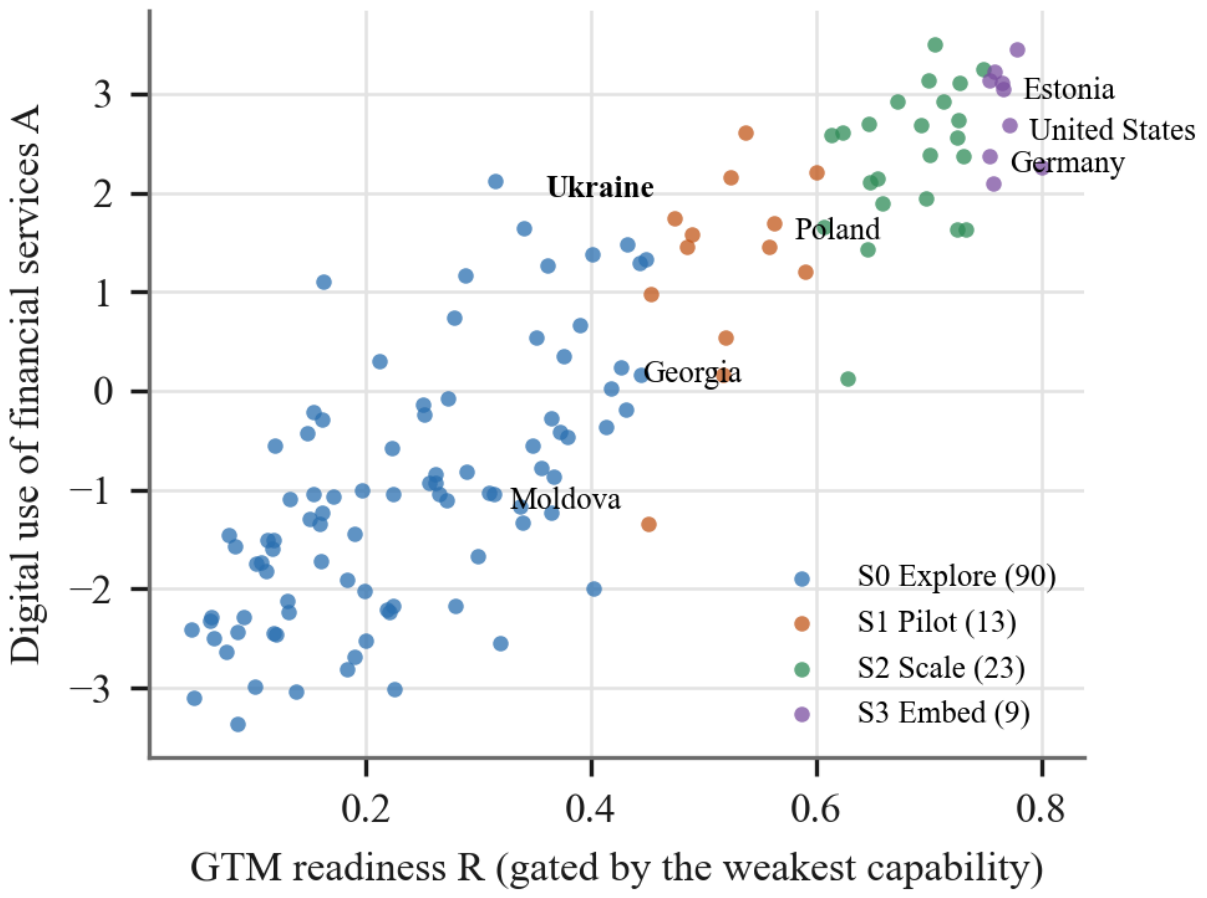

Fig. 6. GTM readiness against digital use of financial services, coloured by stage (135 countries).

Ukraine's position above countries with comparable readiness indicates a substantial difference between current digital usage and the capability index. For banks serving this market, the weak innovation-and-integration pillar presents a more immediate constraint than consumer willingness to use digital services.

### *F. Data-Driven Archetypes and Discriminant Analysis*

We also assessed whether the expert-defined archetypes used in Section VIII resemble patterns in observed data. Earlier studies have applied multidimensional and clustering techniques to Ukrainian bank stability and regional development [137]–[139]. Here the 135 countries were clustered by their four AIPI capability measures using k-means [140]. Silhouette scores [141] were 0.51 for two clusters and 0.47 for three. Three clusters are reported to permit comparison with the three bank archetypes (Table XI, Fig. 7).

TABLE XI. Data-Driven Capability Archetypes (k-Means, 135 Countries)

| Cluster | n | DI | HC | IEI | RE | R | A | Weakest |
| --- | --- | --- | --- | --- | --- | --- | --- | --- |
| K1 constrained | 50 | 0.26 | 0.39 | 0.37 | 0.32 | 0.14 | -1.74 | Data & infra |
| K2 developing | 50 | 0.50 | 0.53 | 0.47 | 0.53 | 0.38 | 0.06 | Innovation |
| K3 leading | 35 | 0.71 | 0.67 | 0.66 | 0.77 | 0.70 | 2.41 | Innovation |

The clusters are broadly ordered by maturity, but they do not coincide with GTM stages (adjusted Rand index 0.39 [142]). The weakest-pillar gate can assign a country to a lower stage despite relatively strong scores elsewhere. Data and infrastructure are limiting in the constrained cluster; innovation and integration have the lowest average values in both the developing and leading clusters.

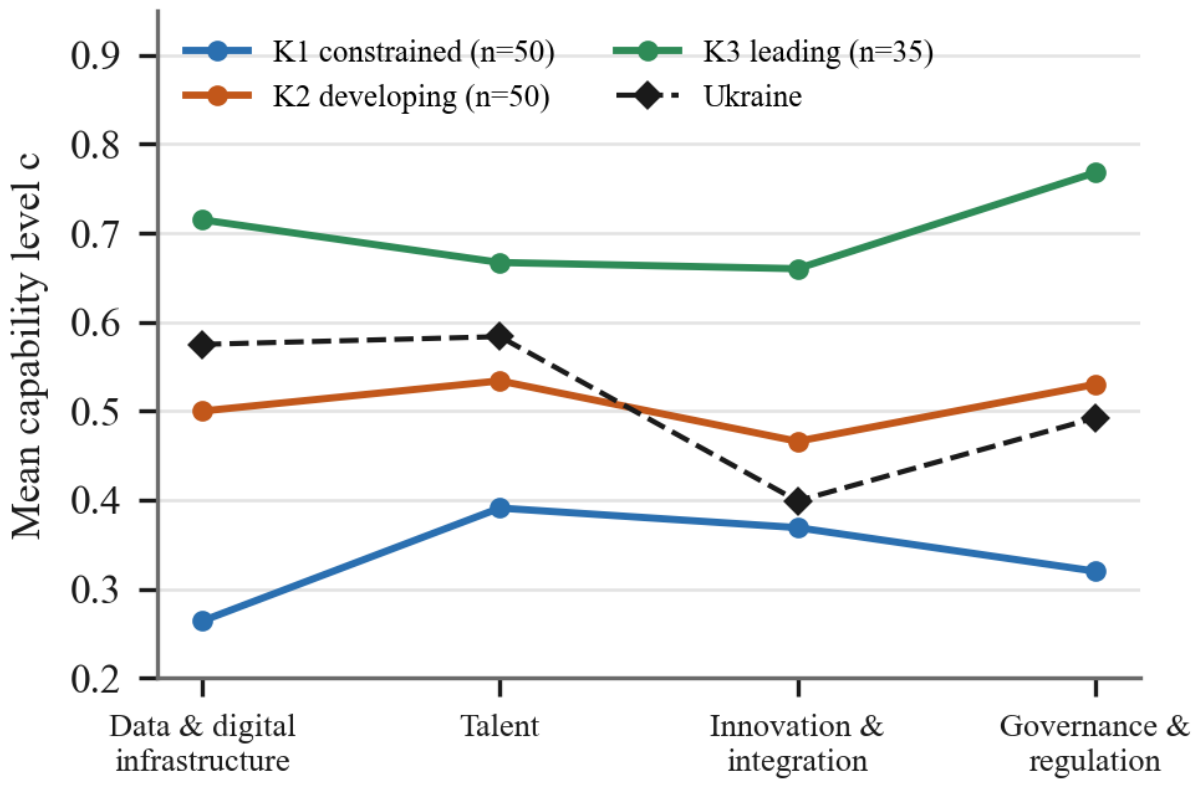

Fig. 7. Mean capability levels of three data-driven archetypes and of Ukraine.

Ukraine is assigned to the developing cluster. Its talent and infrastructure scores exceed that cluster's mean, while innovation is below it; this accords with prior findings about regional innovation constraints and human capital in Ukraine [139], [143]. Linear discriminant analysis [144] predicts the GTM stages from the four pillar scores with cross-validated accuracy of 0.88, compared with 0.67 for the majority-class baseline. Its first discriminant accounts for 96% of separation, with loadings of 0.85–0.97. This result does not independently validate the stages, since the stage labels are calculated from the same inputs; it only indicates that their boundaries are nearly linear in the observed feature space.

The empirical test has a restricted interpretation. It uses one cross-sectional country-level dataset, measures customer behaviour rather than AI deployments within banks, and relies on an index originally developed for preparedness of labour markets. These observations support the plausibility of a readiness construct and its stage ordering in an adjacent domain; they do not establish bank-specific thresholds or causal effects.

## VIII. Top-10 Scenarios and Capability-Based Assessment

### *A. Scenario Catalogue and Demand Evidence*

Ten scenarios were selected from the reviewed material (Table XII): six customer-facing services and four internal applications. Expert value priors v_s take levels 1–5 and reflect reported value pools in operations, marketing, engineering and risk [12], [15]. Regulatory categories follow the AI Act [19].

TABLE XII. Ten GenAI Scenarios with Value Prior, Risk Tier and Complaint Evidence (CFPB, 2023–2025)

| ID | Scenario | v | AI Act tier | Complaints | Growth |
| --- | --- | --- | --- | --- | --- |
| S1 | Conversational servicing & complaint handling | 5 | limited | 273,581 | 2.67 |
| S2 | Fraud, scam & dispute investigation agent | 4 | minimal | 134,709 | 1.70 |
| S3 | Digital onboarding & KYC/AML assistant | 3 | limited | 66,636 | 1.30 |
| S4 | Credit decisioning & loan-servicing copilot | 4 | high | 106,313 | 1.29 |
| S5 | Personalised offers & pricing transparency | 5 | limited | 59,401 | 1.66 |

| ID | Scenario | v | AI Act tier | Complaints | Growth |
| --- | --- | --- | --- | --- | --- |
| S6 | Collections & hardship support | 3 | limited | 45,216 | 1.66 |
| S7 | Regulatory compliance & reporting copilot | 4 | minimal | internal | – |
| S8 | Software engineering & legacy modernisation | 4 | minimal | internal | – |
| S9 | Employee knowledge copilot | 3 | minimal | internal | – |
| S10 | Data governance, quality & lineage automation | 3 | minimal | 46,267 | 3.68 |

Demand estimates were derived from the CFPB Consumer Complaint Database [145]. Of 19.08 million streamed records, we retained complaints about bank products dated 2023–2025 and excluded credit bureaus and third-party debt collectors. The resulting 732,123 complaints were assigned to scenarios through explicit issue-mapping rules. Historical counts are plotted in Fig. 8.

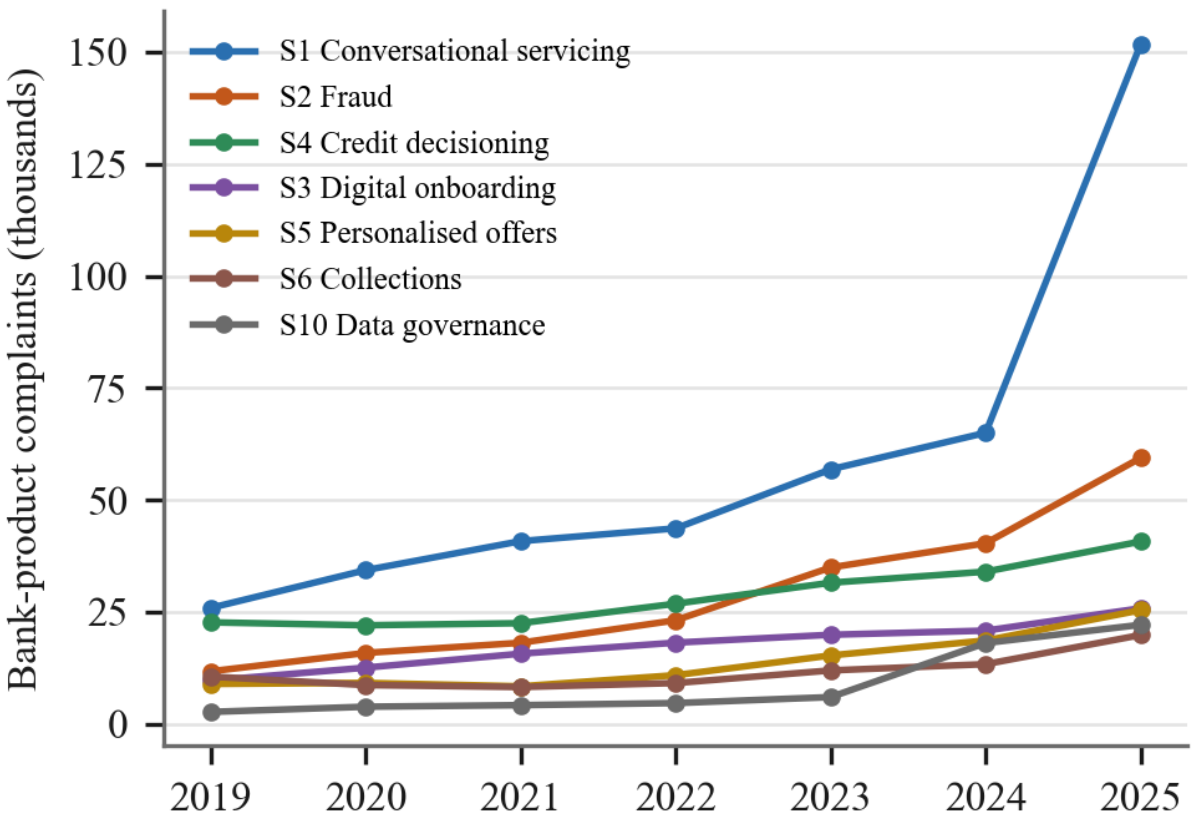

Fig. 8. Bank-product complaints in the CFPB database by scenario, 2019–2025.

Servicing and complaint handling (S1) accounts for 273,581 records and increased 2.7-fold between 2023 and 2025. Fraud and dispute cases (S2) number 134,709; credit and loan servicing (S4) contributes 106,313. Data-accuracy issues (S10) show the fastest growth, at 3.7-fold. Timely company responses were common (94–99%), whereas relief was recorded for only 5–32%. For a conversational assistant, successful resolution is therefore a more informative target than response speed alone. These US complaint data characterise reported problems in that jurisdiction and cannot estimate case volumes in other banking markets.

## *B. Capability Model and Requirements*

The twelve capabilities in Table XIII are aligned with the reference architecture (Fig. 2). Figure 9 provides each scenario's required maturity level, from 0 to 3, for every capability.

TABLE XIII. Capability Model for GenAI Transformation

| ID | Capability | Layer | Frameworks |
| --- | --- | --- | --- |
| C1 | Strategy & value management | Strategy | BSC, OKR |
| C2 | AI governance & compliance | Governance | AI Act, ISO 42001, NBU |
| C3 | Model risk & LLM evaluation | Governance | SR 11-7, NIST AI RMF |
| C4 | Data governance & quality | Data | DAMA, DCAM |
| C5 | Data platform, CDWH & lineage | Data | BCBS 239, lakehouse |
| C6 | Knowledge & document intelligence | Model & knowledge | RAG, search |
| C7 | MLOps / LLMOps platform | Platform | MLOps |
| C8 | Agent orchestration & tool integration | Agents | MCP, A2A |
| C9 | Security, privacy & guardrails | Governance | OWASP, ATLAS |
| C10 | Core-banking integration & APIs | Core & integration | BIAN, APIs |
| C11 | Talent & AI literacy | People | AI literacy |
| C12 | Operating model & change | People | TOGAF, CoE |

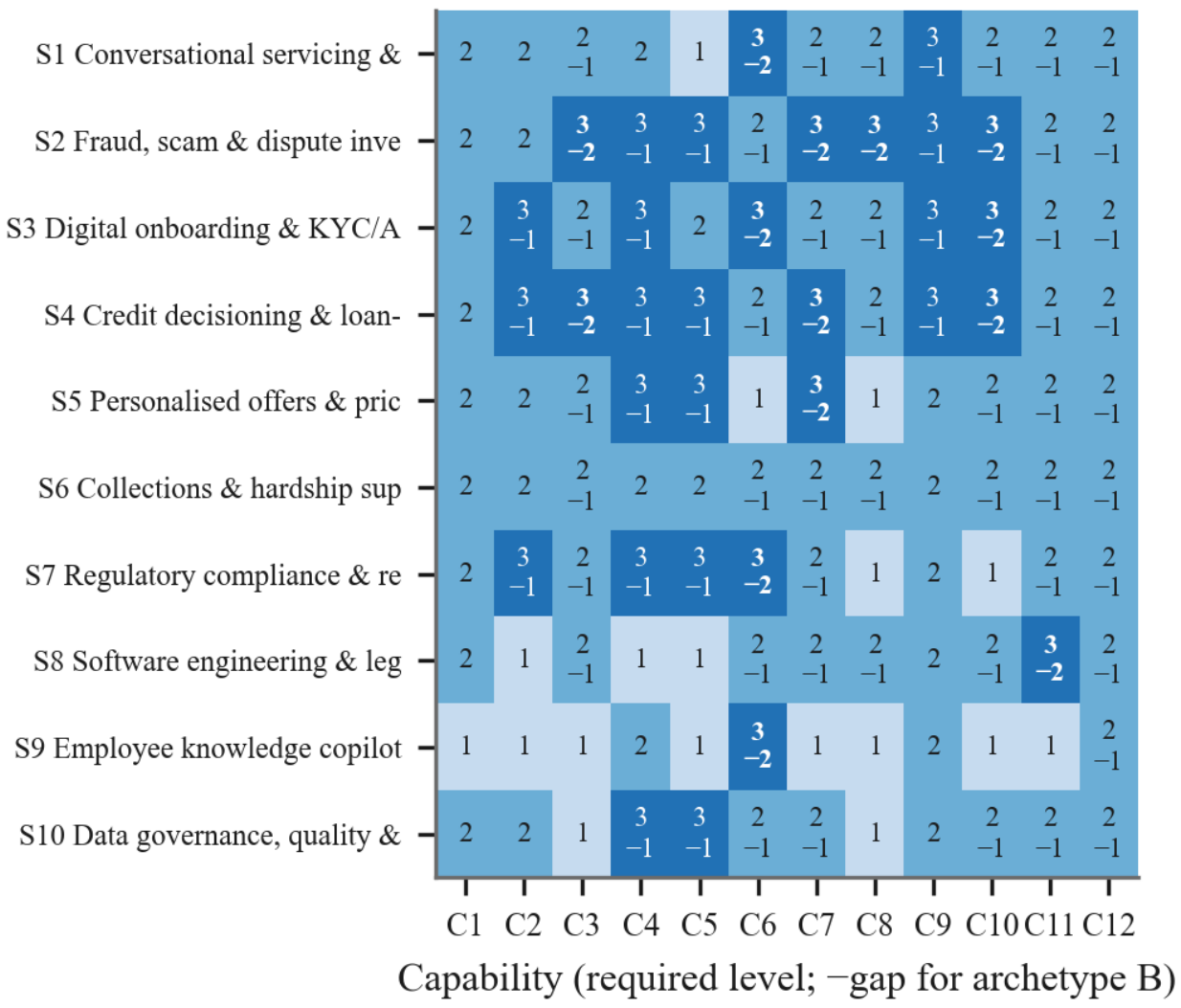

Fig. 9. Required capability levels per scenario; the second number is the gap of archetype B (incumbent universal bank).

The requirement matrix is expert-specified rather than estimated from bank records. High-risk and agentic scenarios were assigned level-3 requirements in model risk, data or integration where relevant; internal copilots depend primarily on knowledge access. Five scenarios require level 3 for knowledge and document intelligence (C6), giving this capability considerable leverage across the portfolio.

## *C. Archetypes, Priorities and Sensitivity*

Because individual bank capability profiles are not public, Table XIV uses three illustrative maturity vectors: a digitally advanced bank, an incumbent universal bank and a bank constrained by data capabilities. None represents an identified institution.

TABLE XIV. MATURITY PROFILES OF THREE ARCHETYPE BANKS (LEVELS 0–3)

| Arch. | 1 | 2 | 3 | 4 | 5 | 6 | 7 | 8 | 9 | 10 | 11 | 12 |
|---|---|---|---|---|---|---|---|---|---|---|---|---|
| A | 3 | 2 | 2 | 3 | 3 | 2 | 3 | 2 | 3 | 3 | 3 | 2 |
| B | 2 | 2 | 1 | 2 | 2 | 1 | 1 | 1 | 2 | 1 | 1 | 1 |
| C | 1 | 1 | 1 | 1 | 1 | 1 | 1 | 1 | 2 | 1 | 1 | 1 |

Columns 1–12 correspond to C1–C12 in Table XIII. Archetypes A, B and C denote the digital leader, incumbent universal bank and data-constrained bank, respectively.

Scenario priorities and feasibility are reported in Fig. 10 and Table XV. The bar labels indicate how often a scenario appears in the top three across 2,000 Monte Carlo draws, with one-level perturbations of requirements and maturity and ±20% perturbations of value priors.

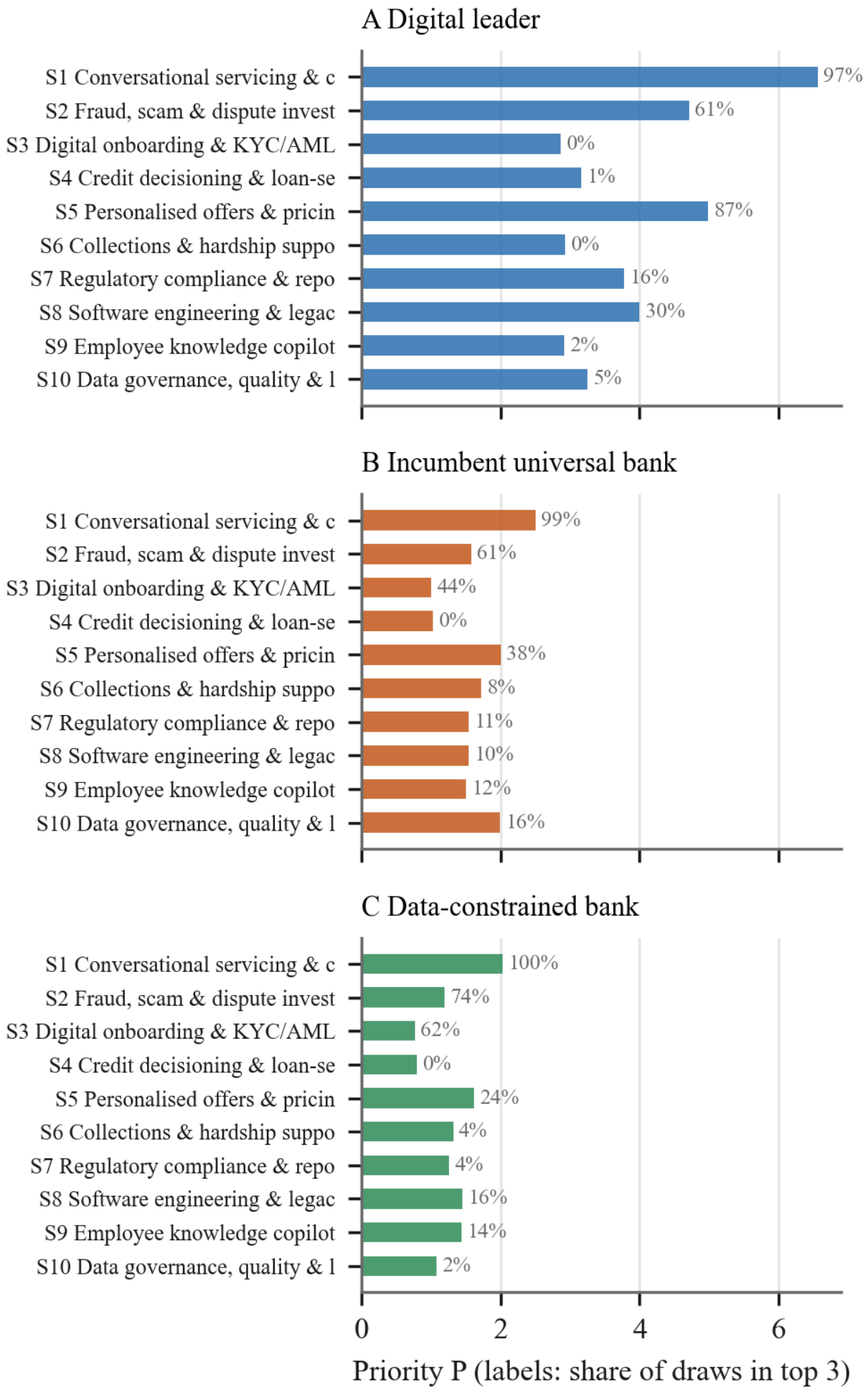

Fig. 10. Scenario priority P for three archetypes; labels give the share of Monte Carlo draws in the top three.

TABLE XV. FEASIBILITY F AND PRIORITY P BY ARCHETYPE

| ID | A leader F / P | B incumbent F / P | C constrained F / P |
|---|---|---|---|
| S1 | 0.97 / 6.56 | 0.37 / 2.50 | 0.30 / 2.03 |
| S2 | 0.94 / 4.71 | 0.32 / 1.58 | 0.24 / 1.19 |
| S3 | 0.94 / 2.86 | 0.33 / 1.00 | 0.26 / 0.77 |
| S4 | 0.94 / 3.16 | 0.31 / 1.03 | 0.24 / 0.80 |
| S5 | 1.00 / 4.99 | 0.40 / 2.00 | 0.32 / 1.62 |
| S6 | 1.00 / 2.92 | 0.59 / 1.73 | 0.45 / 1.32 |
| S7 | 0.94 / 3.78 | 0.39 / 1.54 | 0.32 / 1.26 |
| S8 | 1.00 / 4.00 | 0.39 / 1.54 | 0.36 / 1.45 |
| S9 | 0.97 / 2.92 | 0.50 / 1.50 | 0.48 / 1.44 |
| S10 | 1.00 / 3.25 | 0.61 / 2.00 | 0.33 / 1.08 |

Conversational servicing (S1) ranks first in each archetype and appears among the top three in 97–100% of simulated draws: the observed demand is high and the capability requirements are moderate. Personalised offers (S5) rank second across all three banks. The next scenario is fraud and dispute investigation (S2) for the digital leader, but data governance and lineage automation (S10) for the incumbent; the latter has modest early requirements and supports other scenarios. Credit decisioning (S4) is absent from the top three because it is classified as high-risk under the AI Act and requires level 3 in five capabilities.

Under input perturbation, the digital leader's ranking is comparatively stable (median Kendall $\tau = 0.69$) [146]. The incumbent and data-constrained archetypes have medians of $\tau = 0.54$ and 0.60, respectively. For the two less mature banks, 44% and 61% of draws assigned at least one capability level 0, making all scenarios infeasible. This sensitivity makes documented maturity assessment necessary before portfolio ranking.

## *D. Capability Leverage and a Two-Year Roadmap*

Figure 11 estimates the change in total risk-adjusted scenario value associated with a one-level improvement in each capability ($L_j$).

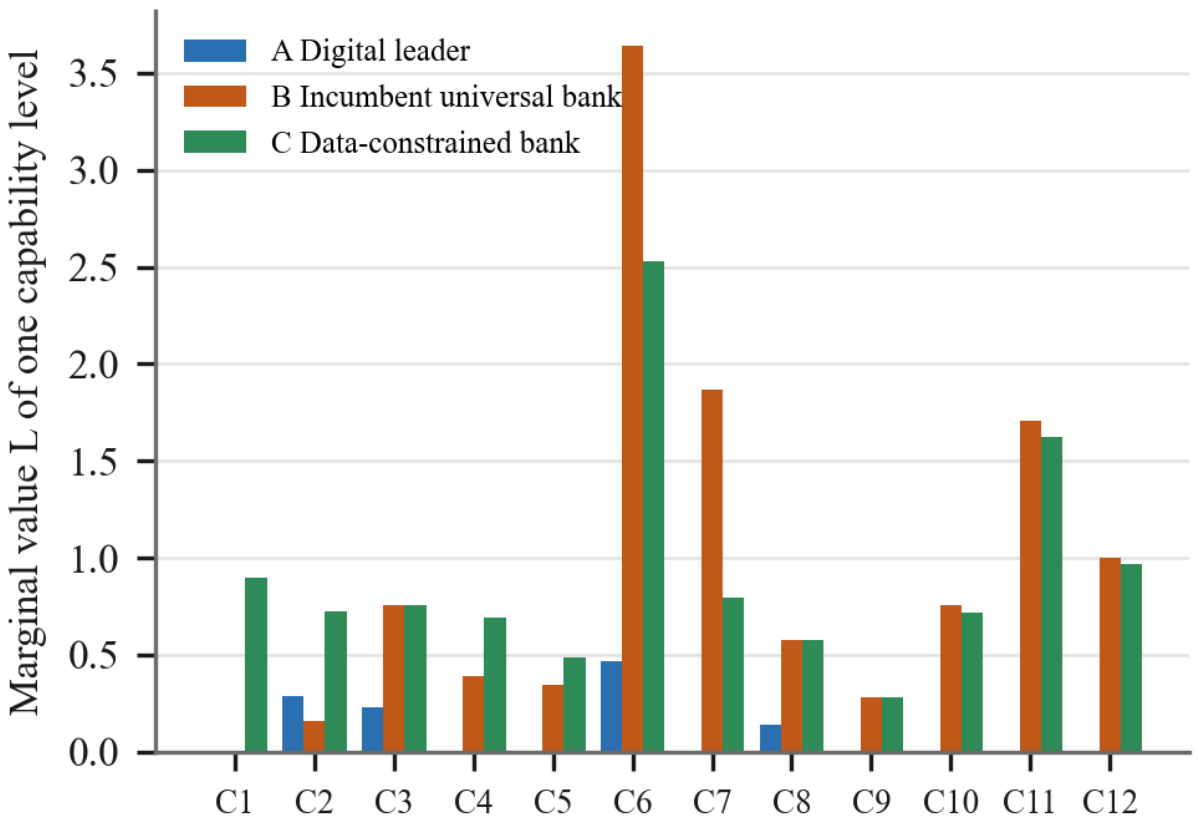

Fig. 11. Marginal value $L_j$ of one capability level for three archetypes.

Knowledge and document intelligence (C6) has the highest marginal value for the incumbent and constrained archetypes: 3.64 and 2.53, respectively. The next priorities are the ML/LLMOps platform (C7) and talent (C11). Governance (C2) offers little additional value to the incumbent because its current score is already 2, although it remains a mandatory condition for high-risk scenarios. Marginal improvements are smaller for the digital leader, where remaining weaknesses concern knowledge access and governance. The greedy investment sequences, with three maturity-level increases per half-year, appear in Table XVI and Fig. 12.

TABLE XVI. Two-Year Capability Roadmap (Three Capability Levels per Half-Year)

| Arch. | Period | Capabilities raised | Ready | Σ P |
|---|---|---|---|---|
| A | Month 6 | C6, C2, C3 | 10 | 40.1 |
| A | Month 12 | C8 | 10 | 40.3 |
| A | Month 18 | – | 10 | 40.3 |
| A | Month 24 | – | 10 | 40.3 |
| B | Month 6 | C6, C7, C11 | 1 | 24.0 |
| B | Month 12 | C12, C10, C3 | 7 | 31.0 |
| B | Month 18 | C8, C4, C5 | 10 | 37.9 |
| B | Month 24 | C9, C6, C7 | 10 | 39.2 |
| C | Month 6 | C6, C11, C12 | 1 | 18.4 |
| C | Month 12 | C4, C5, C7 | 1 | 22.8 |
| C | Month 18 | C2, C10, C1 | 3 | 27.9 |
| C | Month 24 | C3, C8, C4 | 10 | 37.3 |

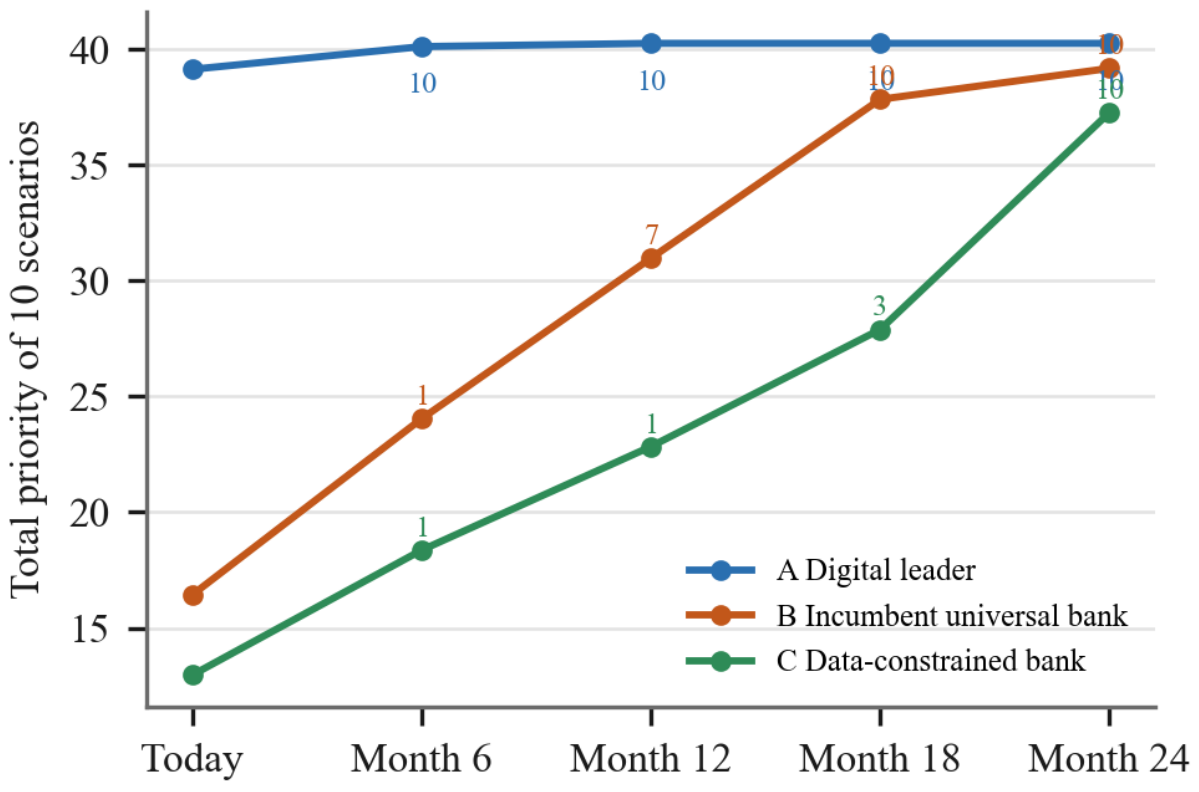

Fig. 12. Total priority of the ten scenarios along the two-year roadmap; labels give the number of scenarios with $F \geq 0.75$.

The incumbent reaches the go-live requirement for seven scenarios within one year and for all ten by month 18. Knowledge access, platform maturity and talent are improved before the operating model, core integration and model-risk capability. The constrained archetype requires the full two years. Sequencing matters: allocating the same nine maturity-level increases in a different order can leave fewer scenarios ready during the first year.

### *E. Alternatives to Capability-Based Planning*

To evaluate capability-based planning (CBP), we used five established prioritisation alternatives and an exhaustive benchmark (Table XVII). Each method received identical inputs: value priors, complaint-based demand, regulatory tiers, scenario requirements and current maturity.

TABLE XVII. Prioritisation Methods Compared with Capability-Based Planning

| Method | Logic | Compensatory | Strength / weakness |
|---|---|---|---|
| CBP (GTM) | Gated feasibility; plan by capability leverage $L_j$ | No (gate) | Plans investments / sensitive to maturity errors |
| WSM | Weighted sum of normalised criteria | Fully | Simple, transparent / strong value hides missing controls |
| Value–effort | Quick wins first, then V per unit of effort | Partly | Easy to communicate / coarse, ignores shared capabilities |
| TOPSIS | Closeness to the ideal and distance from the worst | Fully | Uses all criteria / sensitive to criterion ranges |
| PROMETHEE II | Net outranking flow, V-shape preference | Partly | Handles thresholds / needs preference parameters |
| Demand-led | Observed complaint demand only | – | Data-driven / ignores feasibility and internal use cases |
| Optimum | Exact best allocation of a capability budget | – | Upper bound / needs full model, not a ranking |

The comparison includes the weighted-sum and TOPSIS methods [106], [107], PROMETHEE II outranking [147], and the value–effort matrix used in portfolio planning [148]. The exhaustive optimum [149] checks every allocation of up to B capability levels and chooses the greatest risk-adjusted total among scenarios meeting $F_s \geq 0.75$. For the scoring methods, the five normalised criteria have weights 0.30 for value prior, 0.20 for demand, 0.25 for average sufficiency, 0.15 for risk discount and 0.10 for effort (the summed capability gaps).

A ranking of use cases and a budgeted capability plan are different outputs. We made them comparable by converting each scenario ranking into an investment sequence: take scenarios in rank order and purchase the least costly capability improvements needed to reach feasibility 0.75, subject to the remaining budget. CBP instead chooses improvements by their marginal value across scenarios. All resulting plans were evaluated using the same feasible-value objective. Additional comparisons cover Kendall rank agreement, stability under the perturbations of Section VIII-C, and top-three scenarios with capability gaps of at least two levels.

### *F. Comparison Results*

Figure 13 reports pairwise Kendall rank correlations for the six prioritisation methods, averaged over the three archetypes.

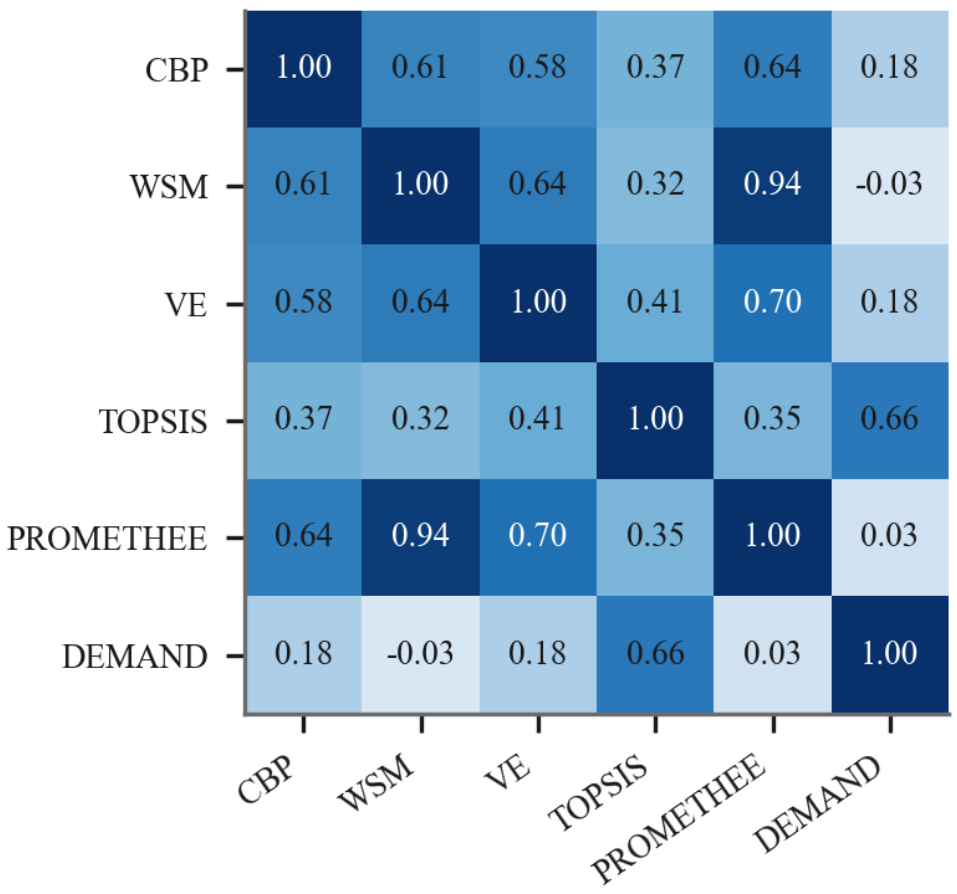

Fig. 13. Kendall τ between the scenario rankings of six methods, averaged over three archetypes.

Pairwise agreement is uneven. CBP's strongest association is with PROMETHEE II ($\tau = 0.64$), followed by the weighted sum (0.61) and the value–effort ranking (0.58); agreement is lower with TOPSIS (0.37) and demand-only ordering (0.18). The weighted sum and PROMETHEE II correlate at 0.94, reflecting their near-equivalence under the chosen linear preferences and V-shape thresholds. TOPSIS correlates more closely with demand (0.66), the criterion with the broadest range. Consequently, the method can change both the members and the order of the leading scenario set.

TABLE XVIII. Comparison of Prioritisation Methods (Archetypes B and C)

| Method | τ vs CBP | Top 3 (B) | Eff. B | Eff. C | Stab. B |
| --- | --- | --- | --- | --- | --- |
| CBP | 1.00 | S1, S5, S10 | 1.000 | 0.970 | 0.54 |
| WSM | 0.61 | S1, S5, S9 | 0.955 | 0.928 | 0.73 |
| Value–effort | 0.58 | S5, S8, S1 | 0.931 | 0.928 | 0.64 |
| TOPSIS | 0.37 | S1, S2, S4 | 0.955 | 0.928 | 0.73 |
| PROMETHEE | 0.64 | S1, S5, S9 | 0.955 | 0.928 | 0.73 |
| Demand-led | 0.18 | S1, S2, S4 | 0.940 | 0.928 | 0.99 |
| Optimum | – | – | 1.000 | 1.000 | – |

Table XVIII compares methods using two measures. Efficiency is the ratio of the areas under the feasible-value versus budget curves, calculated over budgets of 2–14 capability levels. Stability is the median Kendall correlation under perturbed inputs. Figure 14 plots the value–budget relationships.

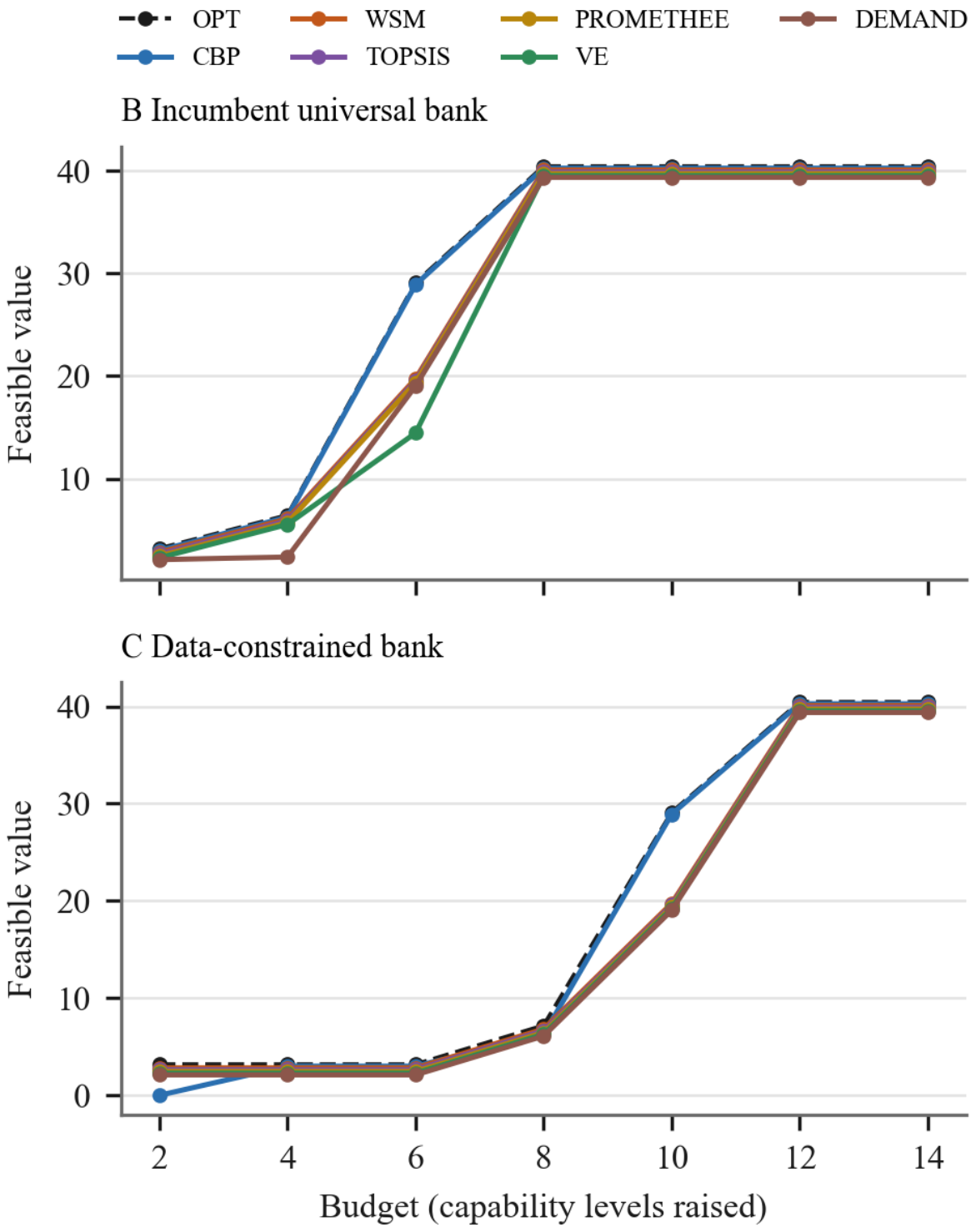

Fig. 14. Feasible risk-adjusted value against the capability budget for archetypes B and C; small vertical offsets separate overlapping lines.

For the incumbent, CBP matches the exhaustive optimum at every tested budget (efficiency 1.000). With six capability-level increases, corresponding to the first-year plan in Section VIII-D, CBP makes seven scenarios feasible with total value 28.9. The weighted sum, TOPSIS, PROMETHEE II and demand-led plans make five feasible (19.9); the value–effort plan makes four (15.2). Improving shared knowledge, platform and talent capabilities benefits several scenarios simultaneously, whereas scenario-by-scenario allocation can spend the budget on specialised gaps. For the constrained bank, CBP has the highest aggregate efficiency (0.970 versus 0.928), but not at budgets of two and eight levels. At those budgets, greedy one-step leverage overlooks a pair of coordinated improvements that would unlock an inexpensive scenario. Thresholded feasibility is not submodular, so a general optimality guarantee does not follow from greedy selection [150]. With twelve capabilities, exhaustive optimisation remains a useful benchmark.

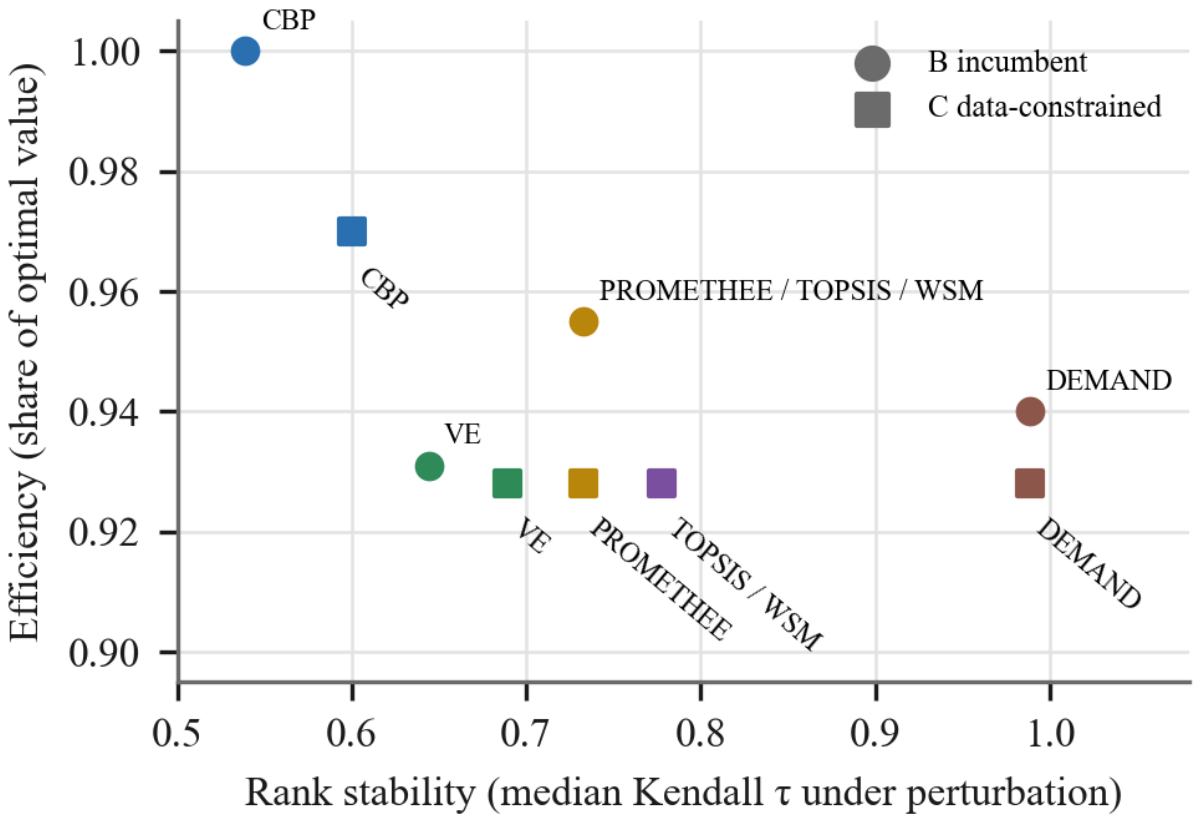

Fig. 15. Efficiency against rank stability for six methods (archetypes B and C).

Figure 15 contrasts allocation efficiency with ranking stability. CBP has the least stable order (median $\tau = 0.54$ for archetype B and 0.60 for C): small shifts in assessed maturity affect the weakest-capability gate. Scoring alternatives achieve 0.64–0.78, while demand-only ordering appears nearly invariant because its observed demand inputs were left unchanged. Every method still ranks at least two scenarios with two-level capability gaps among the top three for less mature banks. Scenario ranking alone therefore cannot replace an investment plan.

These comparisons suggest separate roles for ranking and investment planning. Weighted scoring and PROMETHEE II produce relatively stable scenario orders that are easier to communicate. CBP provides a stronger basis for sequencing shared capability improvements, at the cost of sensitivity to assessment errors. For small budgets, the exhaustive optimum is a practical check; assessments of capability maturity should be supported by evidence before the resulting sequence is adopted.

### *G. Calibration Sensitivity and Decision Boundaries*

We varied each calibration parameter through its stated range while holding the others at their defaults, and recorded changes in the resulting decisions. Global first-order sensitivity was also estimated from 3,000 random draws of $\theta$ using the variance of conditional means across ten bins [151], [152]. The switching points for the incumbent archetype appear in Table XIX.

TABLE XIX. Decision Boundaries for the Incumbent Bank (One Variable at a Time)

| Variable | Boundary | Decision change |
| --- | --- | --- |
| $\tau$ | ≈ 0.34 | First investment moves from C12 (operating model) to C6 (knowledge) |
| $\tau$ | ≈ 0.39 | Top three: S2 fraud replaces S10 data governance |
| $\tau$ | 0.50 → 0.85 | Scenarios ready after year 1 fall from 10 to 0 |
| $\lambda$ | ≈ 0.16 | Below it, S10 overtakes S1 as the top scenario |
| $\rho_{lim}$ | ≈ 0.28 | Above it, S10 overtakes S1; S2 enters the top three at 0.30 |
| $\rho_{high}$ | 0–0.80 | No decision changes |
| $F*$ | every ≈ 0.04 | One scenario fewer ready after year 1 (9 at 0.63, 1 at 0.95) |
| $\beta$ | 2 → 3 | Scenarios ready after year 1 rise from 2 to 7, and to 10 at $\beta = 4$ |
| $\kappa_{int}$ | ≈ 1.31 | S7 compliance and S8 engineering replace S5 and S10 in the top three |

The parameters have different decision effects. Threshold and delivery settings ($\tau$, $F*$, $\beta$) determine the first-year number of scenarios reaching go-live; the discontinuities are shown in Fig. 16. Value weights ($\lambda$, $\rho_{lim}$, $\kappa_{int}$) mainly reorder scenarios. Varying the high-risk discount does not change decisions in these archetypes: credit decisioning lacks the required capabilities and remains outside the first wave irrespective of its discount.

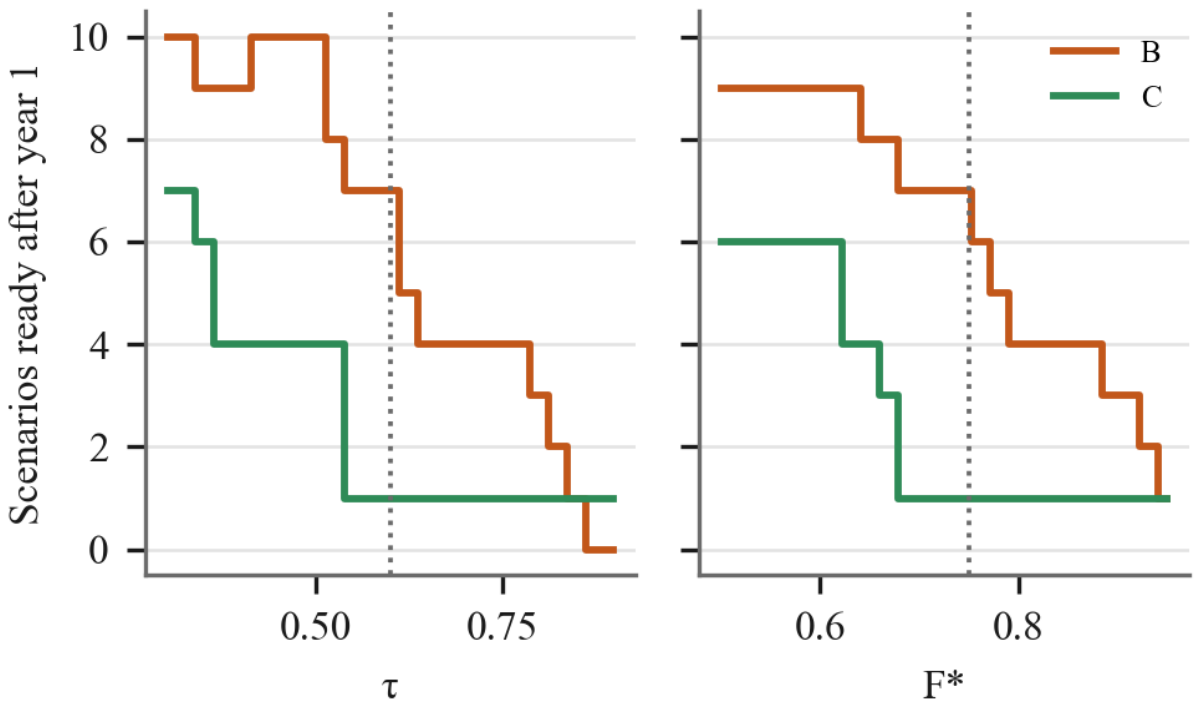

Fig. 16. Scenarios ready after one year against the gate threshold $\tau$ and the readiness threshold $F*$ (dotted lines: defaults).

The global sensitivity results in Fig. 17 show that half-year delivery capacity $\beta$ contributes most to variance in first-year feasible value ($S_1 = 0.47$ for the incumbent and 0.29 for the constrained bank). The next contributions come from $\tau$ and $F*$ (0.22–0.33). Changes in the top-three set are driven mainly by $\tau$, $\kappa_{int}$ and $\rho_{lim}$ (0.15–0.23 for the incumbent), with little influence from $\lambda$ or $\rho_{high}$. Across the full sampling ranges, the incumbent retains its original top three in 51% of draws, yet selects C6 as the first investment in 92%.

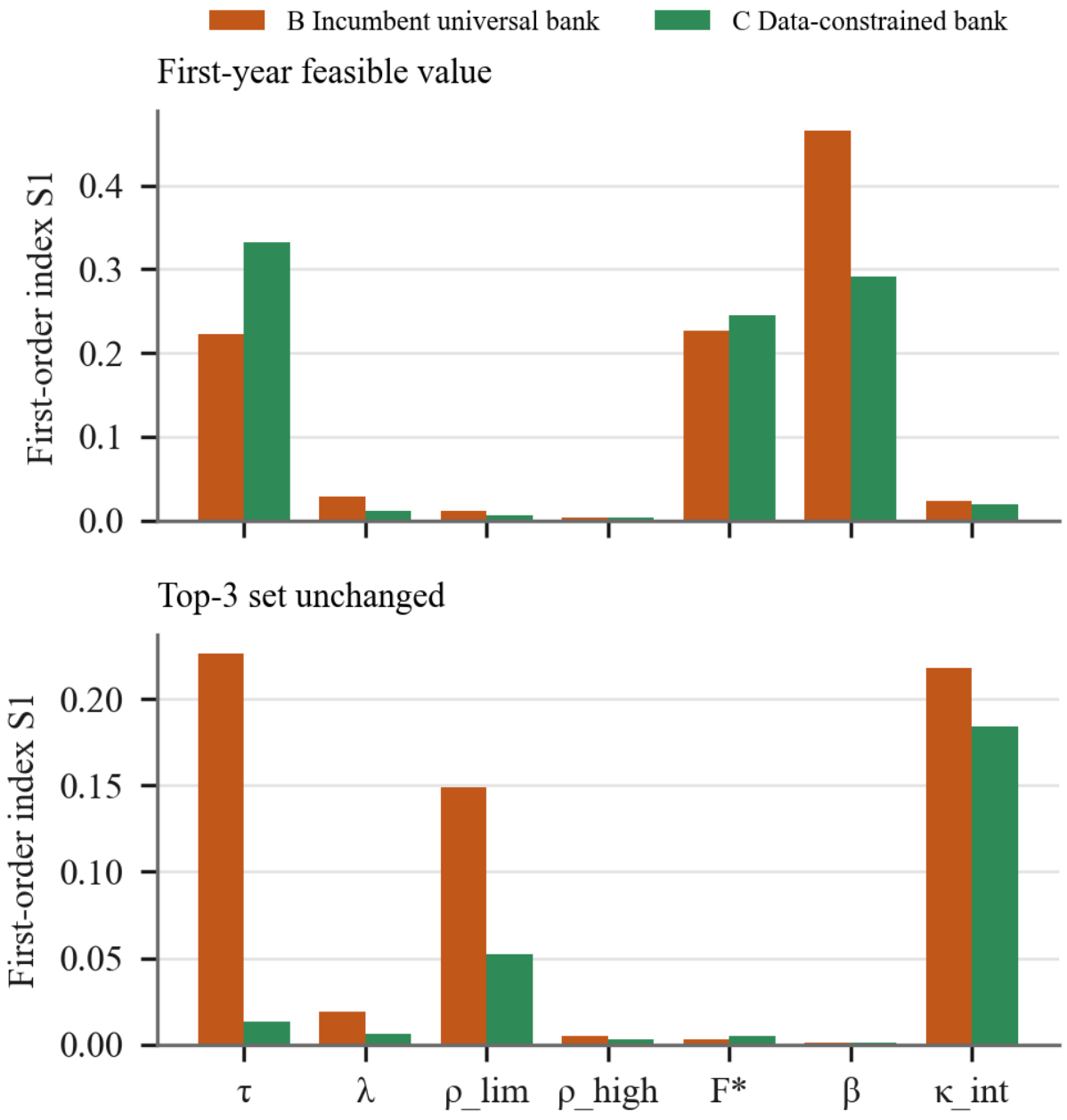

Fig. 17. First-order sensitivity of first-year value and of the top-3 set to the calibration variables (3,000 random draws of $\theta$).

The leading investment choice is considerably more robust than the order of the top three scenarios. Figure 18 indicates that uncertainty in assessed maturity m can outweigh variation in the calibration settings $\theta$.

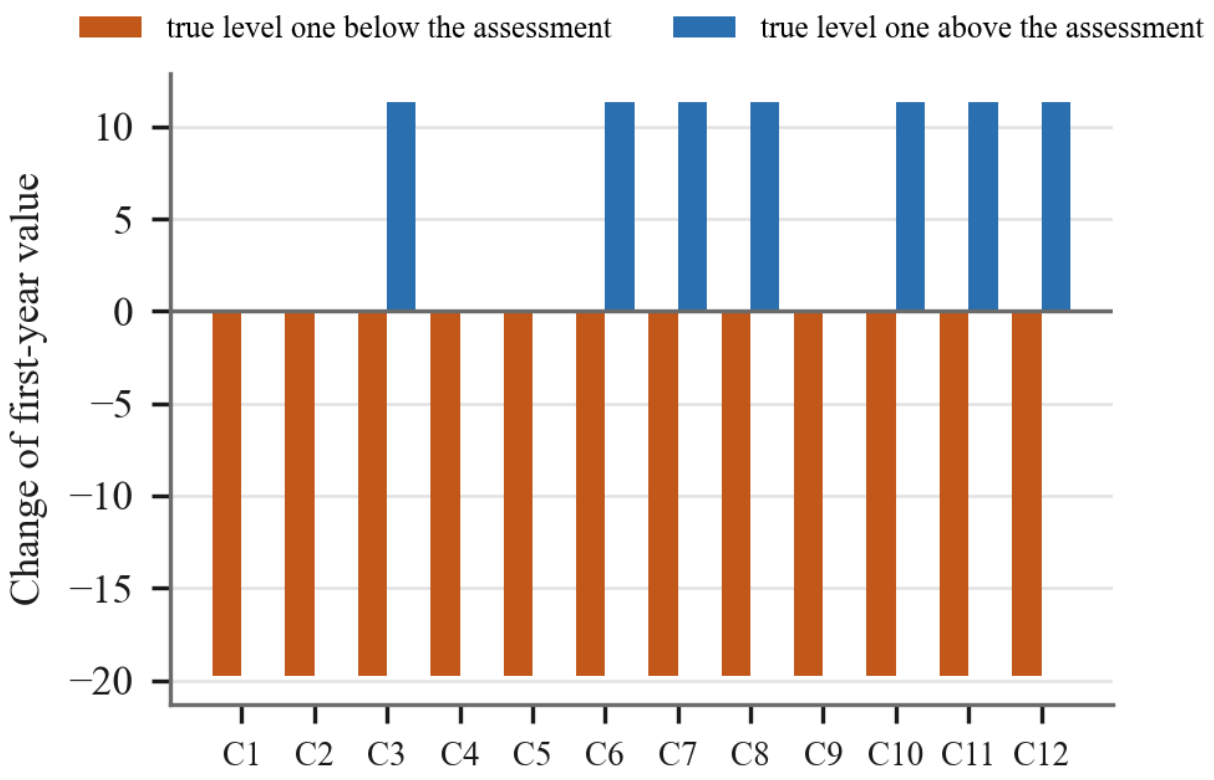

Fig. 18. Change of first-year feasible value of the incumbent bank when one capability is one level below or above its assessed level.

A downward one-level error in any assessed incumbent capability reduces first-year value from 28.9 to 9.2 (68%) and changes the leading three scenarios in nine of twelve cases. When seven capabilities are one level higher, value reaches 40.3. For the constrained archetype, every one-level error changes the top-three selection. Maturity-assessment accuracy therefore dominates many of the policy sensitivities. Effort should first be directed to verifying $m$, then to estimating delivery capacity $\beta$ and calibrating thresholds $\tau$ and $F^*$, before refining the remaining value weights.

## *H. Evidence Gate: How Much Verification Is Enough*

To estimate the evidence threshold $\tau_e$, we simulated one-level mistakes in maturity scoring. The error probability was 0.05 for a verified capability and 0.40 for an unverified capability, representing the assumed difference between documented and self-reported assessments [118], [128]. At each count of verified capabilities, 300 maturity vectors were sampled using either random verification or critical-first verification. We compared the decisions from these vectors against the decisions at the true maturity profile (Fig. 19).

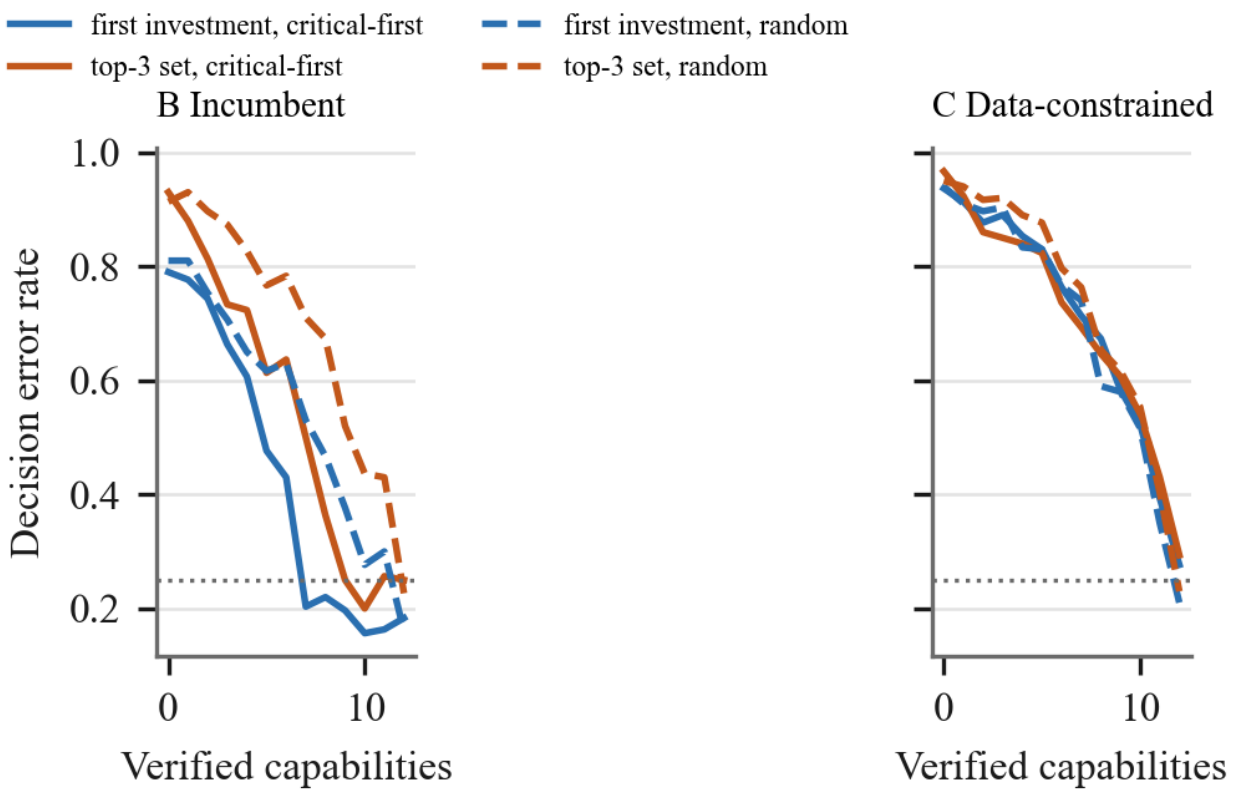

Fig. 19. Decision error against the number of verified capabilities; dotted line: 25% tolerance.

Without verification, the incumbent selects the wrong first investment in 79% of simulations and the wrong top three in 93%. Checking the seven critical capabilities C6, C11, C3, C7, C8, C10 and C12 reduces first-investment error to 20%; choosing seven capabilities at random leaves 53% error. Top-three error drops below the 25% tolerance after nine critical verifications, compared with twelve under random verification. Even full verification does not eliminate variation in first-year value: with 5% residual error on each of twelve capabilities, at least one level is changed in almost half the draws. No tested verification level achieves a 25% decision-error bound for the constrained archetype, whose maturity lies near many switching points. A practical policy is to verify influential capabilities first, allow the first-investment decision at approximately 60% critical coverage ($C_e \approx 0.6$), and retain REVIEW status for the scenario ranking until about 75% coverage.

## *I. Risk-Aware Scenario Portfolio*

For the portfolio experiment, Table XX reports risk-adjusted three-scenario selections under 2,000 Monte Carlo draws. The complete set of 120 candidate portfolios for the incumbent is shown in Fig. 20.

TABLE XX. Risk-Aware Choice of Three Scenarios (2,000 Monte Carlo Draws)

| Arch. | $\lambda_r$ | Portfolio | $E[\Sigma P]$ | SD | = det. top 3 |
| --- | --- | --- | --- | --- | --- |
| A | 0 | S1, S2, S5 | 14.42 | 2.39 | yes |
| A | 0.5 | S1, S2, S5 | 14.42 | 2.39 | yes |
| A | 1 | S1, S2, S5 | 14.42 | 2.39 | yes |
| A | 2 | S1, S5, S8 | 14.03 | 2.08 | no |
| B | 0 | S1, S5, S7 | 3.23 | 3.28 | no |
| B | 0.5 | S1, S5, S9 | 3.23 | 3.24 | no |
| B | 1 | S5, S7, S9 | 2.73 | 2.67 | no |
| B | 2 | S3, S4, S9 | 1.90 | 1.91 | no |
| C | 0 | S1, S5, S9 | 1.82 | 2.58 | no |
| C | 0.5 | S1, S5, S9 | 1.82 | 2.58 | no |
| C | 1 | S3, S4, S9 | 1.09 | 1.55 | no |
| C | 2 | S3, S4, S10 | 0.94 | 1.40 | no |

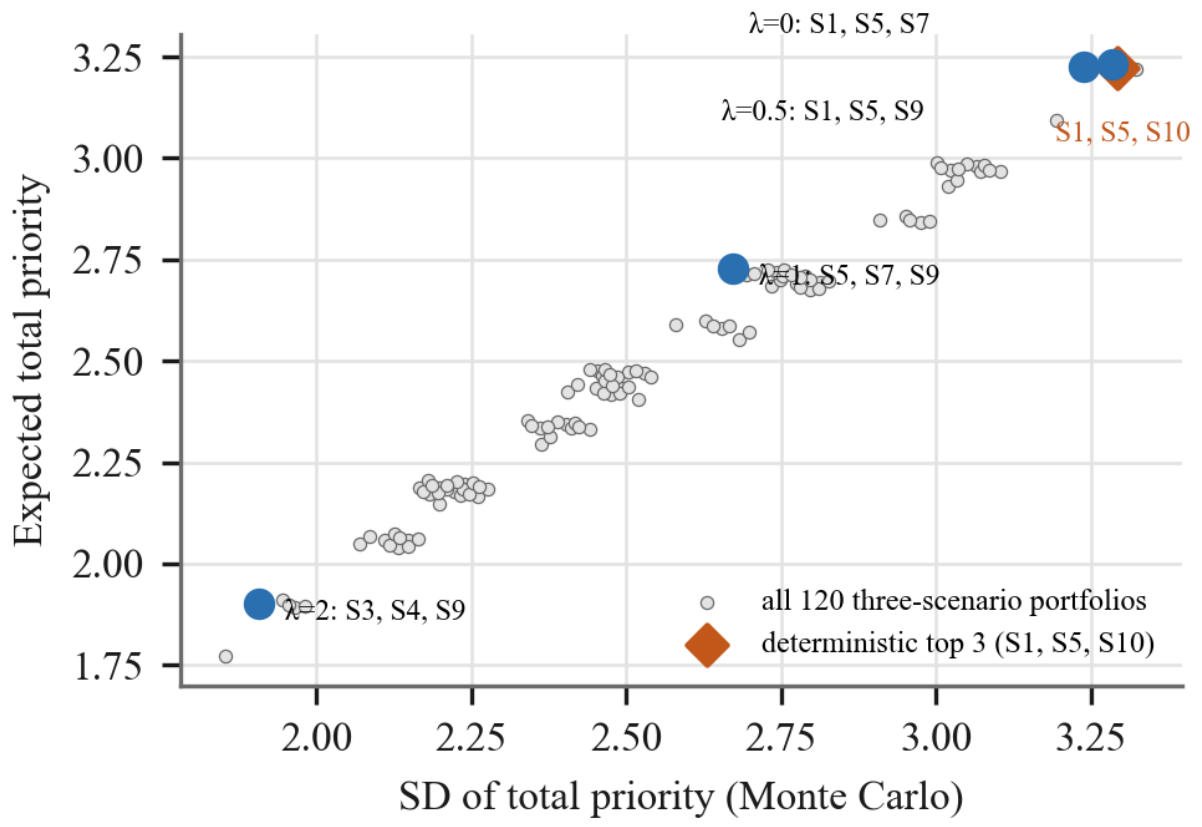

Fig. 20. Expected total priority against its standard deviation for all three-scenario portfolios of the incumbent bank.

For the digital leader, the deterministic combination S1, S2 and S5 remains optimal up to $\lambda_r = 1$. The incumbent's original top three (S1, S5 and S10) have expected total priority 3.22, compared with the optimal 3.23. Under risk neutrality, S7 replaces S10 because regulatory compliance requires less agent orchestration (C8 at level 1) and retains more priority under uncertain inputs. Moderate risk aversion brings in the employee knowledge copilot (S9), which has lower capability requirements. At $\lambda_r = 2$, the chosen combinations have low variance largely because they have low value, as illustrated by S3, S4 and S9. We therefore restrict practical risk-aversion checks to $\lambda_r \leq 1$ and compare them with the deterministic ranking rather than treating lower volatility as an objective in itself.

# IX. GenAI-Enabled Financial Products and Services

The deployment scenarios can be translated into specific financial services, as shown by segment in Table XXI. Each proposition is linked to the relevant scenarios and prerequisite capabilities. This extends our earlier work on customer goals, criteria and financial-proposal information sources [25]–[27], [153]. Creditworthiness models developed using machine learning [154] illustrate the validation baseline required for scenario S4 before adding a generative component.

TABLE XXI. GenAI-Enabled Financial Propositions by Segment

| Segment | Proposition | Scenario | Key capabilities |
| --- | --- | --- | --- |
| Retail | 24/7 assistant for accounts, cards and complaints | S1 | C6, C9, C10 |
| Retail | Personal finance coach and next-best offer | S5 | C4, C5, C7 |
| Retail | Scam warning and dispute filing in the app | S2 | C3, C8, C9 |
| Retail | Hardship and restructuring advisor | S6 | C2, C6, C10 |
| SME | Loan application copilot with document extraction | S3, S4 | C2, C3, C6 |
| SME | Cash-flow forecast and working-capital offers | S5 | C5, C7 |
| Corporate | Relationship-manager copilot and credit memo drafting | S4, S9 | C3, C6 |
| Corporate | Trade-finance document checking | S3, S7 | C6, C8 |
| Wealth | Portfolio explanation and suitability drafting | S5, S7 | C2, C3, C6 |
| All | Regulatory reporting and policy Q&A | S7, S9 | C2, C6 |

Explanatory and summarisation services can generally be introduced before systems that recommend products or affect lending decisions. The latter require suitability controls, fair-lending assessment and compliance with the applicable AI Act provisions [3], [19], [82], together with level-3 governance and model-risk capabilities. Product selection should account for documented customer objectives and constraints, not only the bank's revenue target [25].

# X. Text Analytics in the Transformation

## *A. Role and Benefits*

Banks maintain substantial text collections: customer complaints, chat and call transcripts, correspondence, credit files, contracts, KYC documentation, policy documents, regulations and market information. Economic and financial text analysis is an established field [155], [156], spanning dictionaries and topic models [157]–[159] as well as domain language models [160], [161]. Instruction-driven extraction and classification reduce the need to train a separate supervised model for every task; retrieval can also associate generated statements with supporting documents [50], [162]. In security operations, text-stream analysis can identify scam and social-engineering indicators [163]. Table XXII relates these applications to the ten scenarios.

TABLE XXII. Text Analytics per Scenario: Sources, Tasks and Expected Benefit

| ID | Text sources | Tasks | Benefit (KPI) |
| --- | --- | --- | --- |
| S1 | Chats, calls, complaints | Intent, root cause, summary, RAG answer | Resolution rate, cost-to-serve |
| S2 | Dispute notes, scam reports, messages | Scam-pattern detection, case summary | Fraud loss, investigation time |
| S3 | ID and KYC documents, adverse media | Extraction, entity matching, screening | Onboarding time, false hits |
| S4 | Credit files, financial statements | Extraction, covenant check, memo draft | Time-to-decision, overrides |
| S5 | Product terms, interactions | Need detection, disclosure check | Conversion, complaint rate |
| S6 | Hardship messages, call notes | Vulnerability flags, tone, summary | Cure rate, complaints |
| S7 | Regulations, policies, reports | Change detection, obligation mapping | Coverage, review effort |
| S8 | Code, tickets, specifications | Code-to-text, spec extraction | Lead time, defect rate |
| S9 | Policies, procedures, wikis | Semantic search, Q&A | Search time, answer accuracy |
| S10 | Data dictionaries, SQL, reports | Metadata and lineage extraction | Lineage coverage |

Across the scenarios in Table XXII, text processing has three distinct uses. Extracted fields and case summaries reduce the manual reading burden; categorisation of obligations and causes makes patterns accessible across many records; and source references allow findings to be checked against the original document. That final function is essential for the evidence gate defined in Section VI. The CFPB complaints in Section VIII-A indicate that case resolution and dispute handling warrant particular attention, rather than speed of initial response alone.

## *B. Embedding in Scenarios, Roadmap and Frameworks*

Knowledge and document intelligence (C6) incorporates the core text-processing functions and has the greatest marginal value for the incumbent and constrained archetypes. It requires data governance for unstructured records (C4), model evaluation (C3) and privacy safeguards (C9). These dependencies motivate the early investment in C6 identified by the roadmap. The two-year implementation order is as follows:

- Months 0–6: classify complaints and interactions, identify recurring causes and topic trends, and extract fields from documents for internal analysts; exclude unattended customer-facing responses.
- Months 6–12: introduce a retrieval-grounded servicing assistant (S1), employee knowledge support (S9), and regulatory-change monitoring (S7).

- Months 12–18: analyse scam and dispute narratives (S2), extract credit-file information subject to model-risk review (S4), and automate metadata and lineage capture (S10).
- Months 18–24: allow approved agent workflows to act on documentary evidence, subject to the GTM evidence and go-live controls.

The initial activities use existing complaint and document collections and keep outputs under staff review. Their evaluation establishes baseline measures before customer-facing tools or autonomous actions are introduced. Later releases depend on demonstrated model quality and governance maturity, not only elapsed project time.

Text-derived information must be managed under the same ownership, metadata and retention rules as other banking data [97]. AI management and risk guidance calls for documented evaluation and monitoring [69], [74]. For conversational systems, AI Act transparency obligations [19] apply alongside personal-data protection [81]. AI-system quality models [117], [118] and methods for assessing explainability [164] help define what should be measured. Retrieved evidence permits assessment of answer faithfulness and relevance [165].

Point-in-time validity is required for financial decisions involving retrieved text [25]. At decision time t, a record is admissible only if it was available before $t$. Let record j carry polarity $s_j$, assessed reliability $q_j \in [0, 1]$ and availability timestamp $a_j$. The weighted contextual signal is $S(t) = \frac{\sum_j q_j e^{-\kappa(t-a_j)} s_j}{\sum_j q_j e^{-\kappa(t-a_j)}}$ for records satisfying $a_j \leq t$; parameter $\kappa \geq 0$ sets exponential time decay. When no admissible record exists, the signal is missing, not numerically zero, and the decision proceeds using numerical evidence alone. This constraint prevents hindsight information from entering historical back-tests [63] and leaves an auditable record of which text was available.

### *C. Text Analytics of the Research Corpus*

We used the research corpus as a separate application of text analytics. OpenAlex supplied 1,783 relevant abstracts about GenAI, LLMs and agents in finance and banking published during 2022–2026. Requiring at least two financial terms and excluding medical terms removed off-topic cases, including uses of 'bank' in unrelated contexts, leaving 1,145 abstracts. A TF-IDF representation covering 5,361 terms was analysed with ten-topic non-negative matrix factorisation [157], [159]. Dictionary rules then assigned abstracts to scenarios and capabilities. Across subsamples containing 80% of documents, mean best-match Jaccard agreement for the top ten topic terms was 0.64. Topic labels and counts are given in Table XXIII.

TABLE XXIII. Topics in GenAI-in-Banking Research (NMF, 1,145 Abstracts)

| Topic | Docs | Top terms |
| --- | --- | --- |
| GenAI & fintech innovation | 125 | fintech, generative, intelligence, artificial, artificial intelligence |
| LLM capability & accuracy | 213 | llms, language, large, large language, language llms |
| Agentic AI & governance | 187 | agentic, governance, autonomous, agents, agent |
| Fraud detection | 89 | fraud, detection, fraud detection, generative, learning |
| LLM agents in banks | 147 | bank, memory, agents, agent, llm |
| Central-bank text & policy | 45 | central, central bank, monetary, policy, bank |
| GenAI adoption & risks | 84 | genai, generative, adoption, intelligence genai, generative artificial |
| Digital banking & customers | 128 | banking, customer, digital, banks, banking sector |
| ChatGPT in finance | 51 | chatgpt, chatgpt financial, industry, finance, potential |
| Credit & risk management | 76 | risk, credit, management, risk management, credit risk |

Figure 21 indicates a marked shift in topic shares. Agentic AI and governance increased from 5.7% in 2023 to 24.4% in 2026; LLM agents in banking rose from 5.7% to 19.5%. In contrast, generic ChatGPT-in-finance topics declined from 20.8% to 1.4%. The indexed literature increasingly concerns agent behaviour and oversight rather than general-purpose chatbot applications.

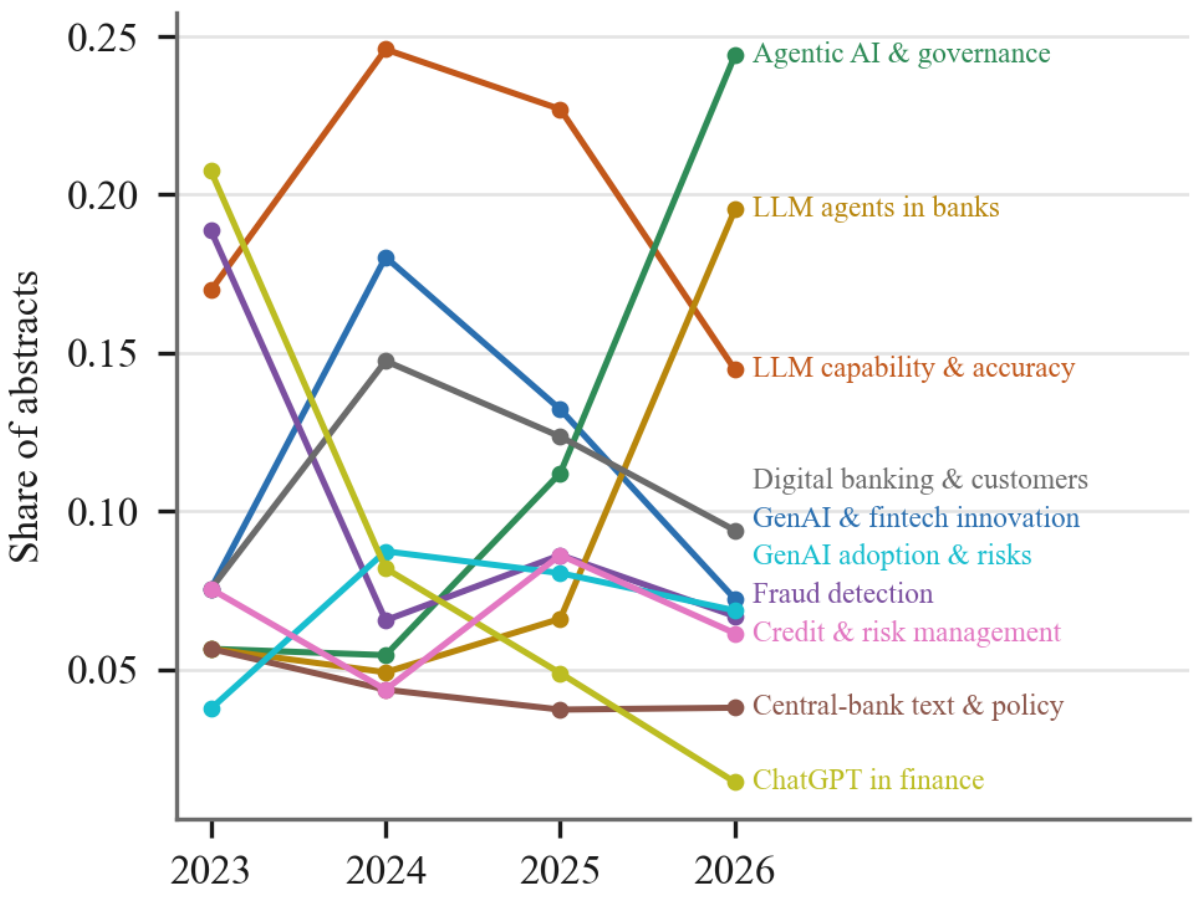

Fig. 21. Share of abstracts by topic and year (2023–2026).

Figure 22 places the research-topic distribution alongside complaint-derived demand and GTM scenario priorities.

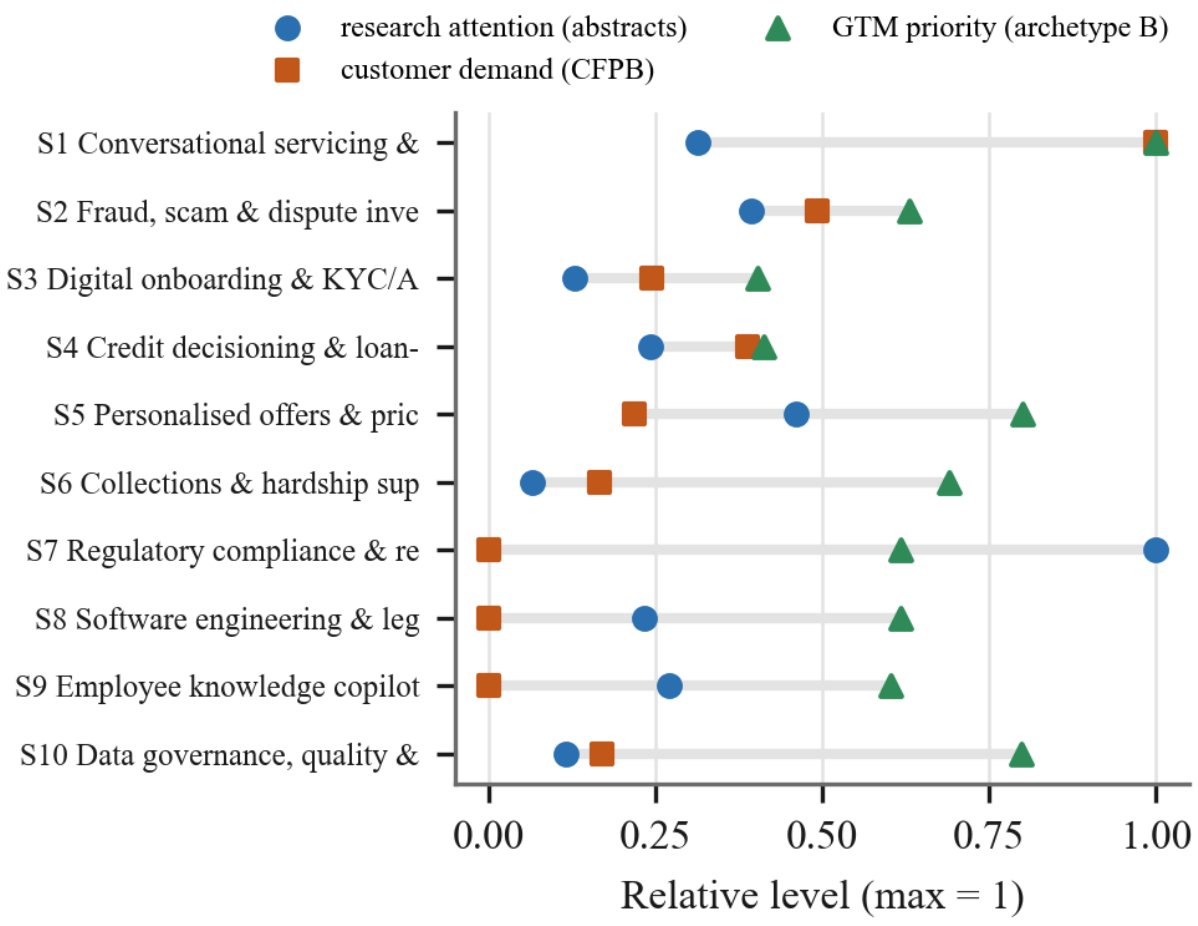

Fig. 22. Research attention, customer demand and GTM priority per scenario, each scaled to its maximum.

Regulatory compliance appears in 51% of the abstracts, personalised offers in 24% and fraud in 20%; collections and data governance appear in only 3% and 6%, respectively. Across seven customer-facing scenarios, research attention correlates moderately with demand (Spearman $\rho = 0.61$, $p = 0.15$) but has little relationship to GTM priority ($\rho = 0.16$). At the capability level, governance accounts for 51% of mentions and evaluation for 35%, compared with 4% for data governance, 5% for strategy and value and 6% for the data platform. The correlation with capability leverage is $\rho = 0.06$. Between 2023 and 2026, the largest relative increases concern onboarding/KYC (×3.9) and data governance (×3.8), both from low initial shares.

### *D. Implications for Practitioners*

The corpus and scenario calculations emphasise different areas. Regulatory governance and model quality receive substantial research attention, whereas knowledge/document intelligence and foundational data capabilities have greater calculated investment leverage in the incumbent and constrained archetypes. Internal complaint and document analysis can therefore inform a bank's own priorities more directly than publication frequency. Retrieval, relevance filtering, topic modelling and dictionary-based scenario mapping provide a feasible initial workflow: existing records become measurable demand signals and help establish KPI baselines while strengthening C6. Interpretation remains limited by OpenAlex relevance ranking, dictionary coverage and the fact that abstracts describe research rather than deployed banking systems.

## XI. Expert Guidance Before an Audit of GenAI Transformation

### *A. What to Request*

Before an assessment interview, the adviser should obtain documentary evidence for the principal capability areas:

- The AI strategy, scenario business cases and use-case register, including accountable owners, deployment stages and KPI baselines.
- The governance policy, AI-risk taxonomy, AI Act and NBU obligation mappings, model inventory and completed validation reports.
- Evidence of data ownership, identified critical data elements, quality measurements and lineage completeness.
- Baseline and target architecture diagrams, platform dependencies, the LLM gateway configuration, vendor contracts and data-residency decisions.
- An agent register detailing callable tools, permissions, required human approvals and audit records.
- Evaluation datasets, independent test outcomes, red-team evidence, incidents and production monitoring records.
- AI-literacy materials, centre-of-excellence responsibilities and implementation/change-management plans.

These requests correspond to the capabilities in Table XIII. An unsubstantiated maturity assessment is itself material because the GTM reduces readiness when a critical capability is weak.

### *B. Questions and Red Flags*

Table XXIV links audit questions to observable deficiencies that warrant lowering or withholding a capability score.

TABLE XXIV. Pre-Audit Checklist: Questions and Red Flags

| Area | Key question | Red flag |
| --- | --- | --- |
| Value | Which KPIs have a baseline? | Value claimed without baseline or control group |
| Portfolio | How are use cases ranked? | Ranking by enthusiasm; many pilots, none in production |
| Governance | Who owns AI risk? | No AI inventory; AI Act tiers not assigned |
| Model risk | How are LLMs validated? | Single LLM-judge scores; no expert sampling |
| Data | Is lineage known for AI inputs? | RAG over unmanaged documents |
| Agents | What can agents do? | Write access without approval or logging |
| Security | Is prompt injection tested? | No red-teaming; secrets in prompts |
| Vendors | What is the exit plan? | One provider, no DORA register entry |
| People | Are staff trained? | Shadow AI use; no literacy programme |
| Monitoring | Is drift monitored? | No production monitoring of quality or cost |
| Data semantics | Are field meanings documented? | Zero and missing treated alike; quote sides unknown |
| Timing | Are as-of dates kept? | Inputs without availability timestamps |
| Text data | Who owns documents and chats? | No retention or access rules for unstructured data |

The data-semantics, timing and document-governance checks reflect difficulties encountered when financial fields lack clear meaning or recorded availability dates [27], [127]. Other controls follow the cited risk studies [31], [64], [67], [75], supervisory guidance [16], [20]–[22], and evaluation and monitoring research [112], [113]. For autonomous agents, unapproved write access, absent action logs and dependence on a single provider without an exit route deserve particular scrutiny.

### *C. Recommendations*

For a one- to two-year transformation horizon, the analysis supports nine operational recommendations:

- Require documentary support for maturity scores before prioritising scenarios: a one-level error can reduce first-year value by two thirds.
- Set delivery throughput and the deployment threshold from operational evidence; both govern what can be released in year one.
- Address a binding low-maturity capability before funding scenarios that depend on it.
- Prioritise document and knowledge access as a reusable foundation for several use cases.
- Begin with servicing and employee-support applications, measuring successful resolution rather than answer volume.

- Delay credit decision support until the required high-risk controls and model validation are in place.
- Use shared model access, evaluation and monitoring services instead of an isolated stack for each use case.
- Limit agent permissions to authorised tools, require approval for consequential actions and retain execution histories.
- Evaluate business value against recorded baselines alongside quality, operational risk and service cost.

The proposed controls accord with the direction of EU and Ukrainian regulation [19], [23], [24] and published evidence of GenAI productivity effects [12], [14]. LLM-supported exploratory assessment may assist analysts [162], but an automatically generated interpretation should meet the same documentary standard as a manually prepared audit finding.

# XII. Discussion

## *A. Answers to the Research Questions*

RQ1 is addressed by the rapid rise of publications on agents and AI governance between 2023 and 2025 and by increasingly specific supervisory requirements. For RQ2, the seven transformation paths differ in the bottlenecks they address; a deployment programme usually combines them in an order determined by capability maturity. RQ3 identifies complementary roles for enterprise architecture, capability planning, data management, model-risk assurance and KPI measurement. For RQ4, the GTM readiness index was evaluated on 135 countries: its gate gives a small improvement in most weight tests, but the index does not explain bank cost-to-income ratios. For RQ5, conversational servicing and personalised offers are the highest-priority scenarios in all three illustrative archetypes, while knowledge access has the greatest investment leverage. Capability-based planning performs better than the five ranking alternatives on value per invested capability level, although its rankings respond more strongly to maturity errors. The calibration experiments identify delivery capacity, maturity assessment and threshold settings as the most consequential inputs. RQ6 is covered by the evidence requests and red flags in Section XI. For RQ7, document and complaint analytics provide data for the high-leverage knowledge capability and should observe point-in-time availability constraints; publication attention is not aligned with capability leverage ($\rho = 0.06$).

## *B. Falsifiable Validation Plan*

A more decisive bank-level test requires longitudinal observations from participating institutions. Following the evidence-aware ablation strategy in [25], four nested versions of the planning method can be compared:

- A: expert value priors without any capability-feasibility adjustment;
- B: A with the GTM capability gate and leverage-based investment selection;
- C: B supplemented by observed demand and text evidence from institutional complaints and documents;
- D: C with mandatory evidence checks and the risk-aware portfolio objective.

For each variant, predicted scenario deployments and expected value should be recorded prospectively for one- and two-year horizons. Ex post evaluation would compare deployment timeliness, achieved versus planned value, regret relative to the best hindsight allocation, and whether decisions placed in REVIEW subsequently proved unsafe to release. The hypothesis would be challenged if capability gating (B) did not improve on value-prior ranking (A), or if evidence and portfolio constraints (D) did not reduce regret relative to C across multiple institutions. Bank financial-health indicators [138] and econometric controls [166], [167] could account for macroeconomic and balance-sheet conditions; availability and cybersecurity models [168] could help distinguish transformation outcomes from unrelated resilience effects.

## *C. Threats to Validity*

Several limits restrict generalisation. The country validation is cross-sectional and measures consumer digital activity, not institutional AI capability or actual deployment. Scenario requirements, value priors and archetype scores are expert-defined; perturbation experiments establish sensitivity to those choices but cannot identify their true values. CFPB records reflect complaints in the United States, and bibliometric trends depend on the search definitions. Bank-specific capability evidence and prospective outcomes are necessary before the proposed investment rules can support operational decisions.

# Conclusions

The GTM links AI transformation decisions to measurable capability prerequisites rather than treating use cases as independent investments. It combines a weakest-capability readiness gate, scenario-level feasibility and priority, investment leverage and an evidence rule for withholding uncertain decisions. Country-level observations for 135 countries support the association between readiness and digital financial use, with only a small advantage from the gate. In the ten-scenario study, conversational servicing and personalised offers lead across three bank archetypes, and knowledge/document intelligence offers the greatest marginal investment value for the less mature banks. Prioritising verification of seven decision-critical capabilities reduces first-investment errors from 79% to 20%. Capability-based planning achieves 97–100% of the optimum across the assessed budgets but has less stable scenario rankings than conventional scoring and outranking methods. The results therefore distinguish two tasks: stable communication of scenario priorities and efficient sequencing of capability investments. Ukraine's digital adoption exceeds the level predicted by its AI-readiness profile; innovation and integration remain its weakest dimension.

A prospective evaluation using bank-level capability assessments and deployment outcomes is required to estimate institution-specific calibration parameters. Extending the GTM to repeated assessments would also permit analysis of changing agent capabilities and controls during operation.

# Declaration on Generative AI

ChatGPT was used for language editing, including grammar, spelling and revision of academic prose. The authors reviewed the changes and retain responsibility for the article's content.

# Data Availability

All data used in this study are publicly available; no proprietary, confidential or bank-internal data were used. Country-level indicators come from the IMF AI

Preparedness Index (April 2024 release, overall index and four pillars; https://www.imf.org/external/datamapper) and from the World Bank Global Findex Database 2025, World Development Indicators and Global Financial Development Database (2014–2025; https://data.worldbank.org), giving a panel of 175 economies. Customer complaint data come from the CFPB Consumer Complaint Database (19.1 million complaints, 2011–2026; https://www.consumerfinance.gov/data-research/consumer-complaints/) and are used only in aggregated form by year, product, issue, channel and company response. Publication counts (2016–2026) and the 1,145 analysed abstracts (2022–2026) come from OpenAlex (https://openalex.org, CC0 licence). All sources were accessed in November 2026. The bank archetypes, capability scores and scenario parameters used in the case study are illustrative values defined in the paper and do not describe any real institution. The processed datasets and the Python scripts that download, aggregate and analyse the data and generate all tables and figures are available from the corresponding author on reasonable request. All stochastic analyses use a fixed random seed, so the reported results can be reproduced exactly.